\documentclass[11pt]{article}

\usepackage[utf8]{inputenc}
\usepackage[T1]{fontenc}
\usepackage[a4paper,margin=1in]{geometry}
\usepackage{amsmath,amssymb}
\DeclareMathSizes{10}{10}{8}{8}
\usepackage{graphicx}
\usepackage{subcaption}
\usepackage[section]{placeins}
\usepackage{booktabs}
\usepackage[numbers]{natbib}
\usepackage[colorlinks=true,linkcolor=blue,citecolor=blue,urlcolor=blue]{hyperref}

\usepackage{authblk}

\graphicspath{{figures/}}

\title{CAGE: Neural Density Functionals for \\ Adsorption in Porous Materials}
\author[1,2]{Jacobus Dijkman}
\author[1]{Youri Ran}
\author[1]{Leontii Shtokolenko}
\author[1]{David Dubbeldam}
\author[1,3]{\authorcr Bernd Ensing}
\author[2,4]{Max Welling}
\author[2]{Jan-Willem van de Meent}
\affil[1]{Van 't Hoff Institute for Molecular Sciences, University of Amsterdam, Amsterdam, the Netherlands}
\affil[2]{Informatics Institute, University of Amsterdam, Amsterdam, the Netherlands}
\affil[3]{AI4Science Laboratory, University of Amsterdam, Amsterdam, the Netherlands}
\affil[4]{CuspAI, Cambridge, UK}
\date{December 27, 2026}

\begin{document}

\maketitle

\begin{abstract}
Classical density functional theory predicts the equilibrium structure and thermodynamics of confined fluids. Its accuracy depends on how well the excess free-energy functional can be approximated. Neural networks have been used to learn the derivative of this functional, the one-body direct correlation functional, from simulation data. We introduce CAGE, a multi-scale neural operator that extends this approach to nanoporous crystals. This setting poses two challenges: sheared unit cells distort the voxel stencils of standard grid convolutions, and sampling noise in grand canonical Monte Carlo (GCMC) densities can cause cDFT fixed-point iterations with the neural functional to diverge. To handle sheared cells, CAGE defines its convolution kernels as continuous functions of physical distance. To prevent the network from learning sampling noise, we train it on pairs of decorrelated estimates of the same density, using one as input and the other to compute the target. We evaluate CAGE on Lennard--Jones methane in hundreds of unseen metal-organic frameworks, from 110 to 500\,K. In ablations at 300\,K, our independent-noise direct-correlation loss enables consistent solver convergence for CAGE in strongly inhomogeneous pores, where plain squared-error training causes solves to diverge. Across temperatures, CAGE reduces the mean density error by a factor of 1.9 to 3.5 relative to PC-SAFT DFT, an established analytical approach. On full isotherms, it reduces errors in loading, excess chemical potential and isosteric heat by factors of 1.8 to 5.2 where the reference simulations are reliable.
\end{abstract}

Adsorption in nanoporous materials is used for gas separation and purification~\citep{perezbotella2022zeolites}. With tunable pore geometries and modular chemistries, these materials, and metal-organic frameworks (MOFs) in particular, span a vast design space~\citep{yaghi2003reticular,wilmer2012hypothetical}, with applications including carbon capture~\citep{dalessandro2010co2}, methane storage~\citep{he2014methane,mason2014naturalgas} and hydrogen storage~\citep{murray2009hydrogen,allendorf2018hydrogen}. Exploring this design space requires screening many candidates assembled from molecular building blocks~\citep{wilmer2012hypothetical,colon2017tobacco} or proposed by generative models~\citep{yao2021generative,park2024diffusion,duan2026generative}.

Molecular simulations, such as grand canonical Monte Carlo (GCMC)~\citep{dubbeldam2016raspa,dufourdecieux2025cdft}, transition-matrix Monte Carlo (TMMC)~\citep{siderius2013tmmc} and molecular dynamics (MD), can predict adsorption in individual frameworks, but are costly to repeat for many candidates. With GCMC, a full isotherm for one framework takes hours to days~\citep{dufourdecieux2025cdft}. High-throughput screenings therefore often rely on low-loading quantities such as Henry coefficients~\citep{li2016water,farmahini2021screening}, which are cheap to compute but do not describe adsorption at higher pressures~\citep{li2016water}. Machine-learning surrogates map structural, chemical or energy-based descriptors directly to macroscopic observables~\citep{jablonka2020bigdata,pardakhti2017descriptors}, and more recently potential-energy grids to 3D adsorbate density fields~\citep{kim2026madfield}. They are fast, but are usually trained for one property at fixed conditions and must be retrained for others~\citep{dufourdecieux2025cdft,jablonka2020bigdata}.

Classical density functional theory (cDFT) provides an alternative rooted in statistical mechanics~\citep{evans1979nature,hansen2013liquids}. Instead of sampling molecular configurations, cDFT minimises a grand-potential functional that yields the equilibrium density profile and grand potential, from which equilibrium thermodynamic quantities can be obtained~\citep{hansen2013liquids}. The excess free-energy functional completely captures the interactions between adsorbate molecules and is independent of their interactions with the framework~\citep{evans1979nature}. For a given adsorbate, the same functional therefore applies in any pore geometry, making cDFT well suited to generalisation across frameworks.

Because an exact expression for this functional is unknown, cDFT relies instead on approximations of it. Analytical functionals typically split the fluid--fluid interactions into a hard-sphere repulsion~\citep{roth2002whitebear,hansengoos2006whitebear,roth2010fmt} and an attraction, each with its own closed-form approximation~\citep{tang2004fmsa,sauer2017pcsaftdft}. For adsorption, commonly used functionals build on perturbed-chain statistical associating fluid theory (PC-SAFT)~\citep{gross2001pcsaft,sauer2017pcsaftdft} and have been applied to porous materials, including MOFs~\citep{sang2021pcsaft,dufourdecieux2025cdft,thiele2026multicomponent} and covalent organic frameworks~\citep{kessler2021cof}. These functionals perform well across many adsorption conditions, but accurately describing strong fluid--fluid correlations under confinement remains an active challenge.

\begin{figure}[t]
  \centering
  \captionsetup{font=small}
  \includegraphics[width=\textwidth]{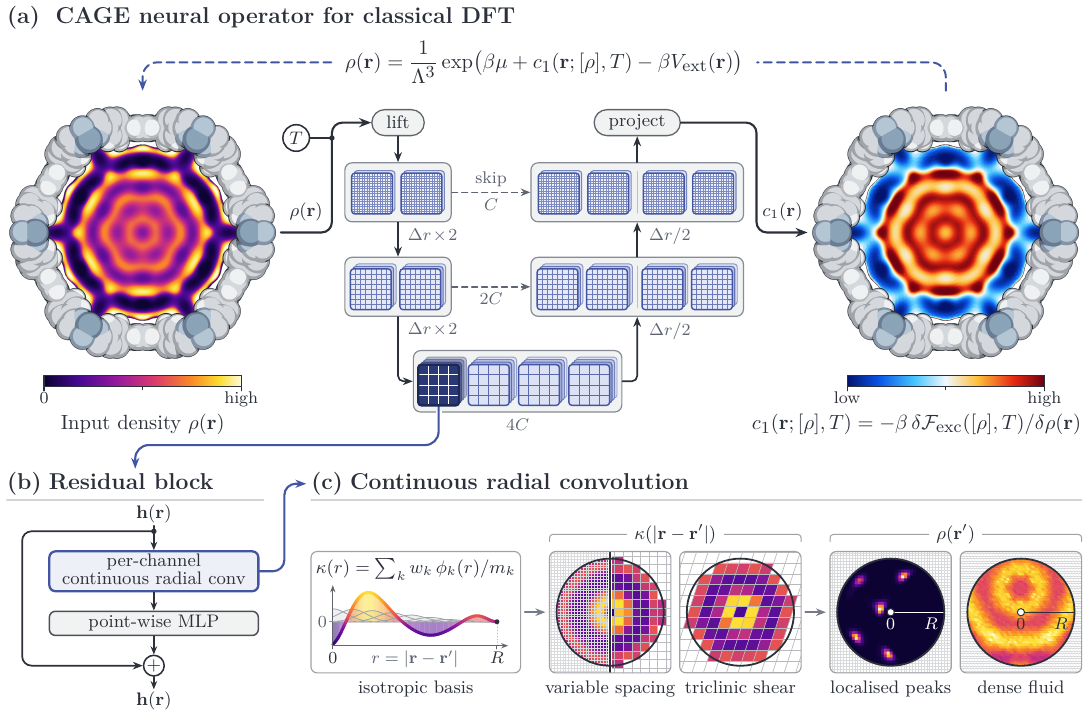}
  \caption{The CAGE neural operator for classical DFT.
  (a) Converged CAGE density $\rho(\mathbf r)$ and one-body direct correlation function $c_1(\mathbf r)$ in a MOF pore. A periodic U-Net computes $c_1(\mathbf r)$ from $\rho(\mathbf r)$ and the temperature $T$ on three resolution levels with $C$, $2C$ and $4C$ channels (Sec.~\ref{supp:cage_spec}). The grand canonical equilibrium density, Eq.~\eqref{eq:el_density}, is determined by the framework--adsorbate potential $V_{\mathrm{ext}}(\mathbf r)$, the chemical potential $\mu$ and $c_1(\mathbf r)$. At each self-consistent iteration, $c_1(\mathbf r)$ is fed back into this expression to give a new estimate of $\rho(\mathbf r)$ (dashed arrow; Sec.~\ref{supp:solver}).
  (b) Residual block, Eq.~\eqref{eq:residual_block}, pairing per-channel continuous radial convolutions with point-wise channel mixing.
  (c) A single learned radial kernel $\kappa(r)$, Eq.~\eqref{eq:basis}, evaluated on grids with varying grid spacings and on a grid with triclinic shear. On the right, density slices $\rho(\mathbf r')$ within the kernel radius $R$ show the large variation in density profiles that need to be captured by the kernels, from sharp localised peaks to smooth dense fluid.}
  \label{fig:method}
\end{figure}

Machine learning has been used to capture such correlations by approximating the excess free-energy functional or its derivative from simulation data~\citep{lin2019cnn,lin2020eql,cats2021ml,sammuller2023neural,sammuller2024why,dijkman2025pcm,sammuller2024local,sammuller2026chempot,simon2025patchy,simon2026mlcdft}. This derivative, the one-body direct correlation functional, is how fluid--fluid interactions enter the equilibrium density. Most neural functionals target reduced geometries~\citep{sammuller2023neural,dijkman2025pcm,sammuller2025coexistence,robitschko2025mixture,yang2025operator,kampa2025metadensity,kampa2026spherical,bui2025ionic,bui2026unified,bui2026dielectro,ram2025ddft,sammuller2024hyper,kampa2026metadirect}, with extensions to two~\citep{glitsch2025higher,bitzer2026rods} and more recently to three dimensions~\citep{cheng2026equivariant,weimar2026cubic,cheng2026ionic}.

Applying neural functionals to nanoporous crystals introduces challenges in geometry, training data and solver stability. Framework unit cells are often sheared, which distorts the voxel stencils of standard grid convolutions, and sharp density peaks in deep adsorption pockets require sub-{\aa}ngstr\"{o}m grids to resolve. Because equilibrium densities must be sampled from simulation on fine three-dimensional grids, sampling noise is difficult to suppress. We find that a neural functional trained with plain squared error fits this noise, and that iterative cDFT solves with it diverge. Computing full isotherms poses another challenge to solver stability, as tight packing near saturation makes the one-body direct correlation functional highly sensitive to small density changes.

To address these challenges, we introduce CAGE (Correlation operator for Adsorbed Guest Equilibria), a neural operator for the one-body direct correlation functional, which uses continuous radial convolutions to handle arbitrary non-orthogonal unit cells and sub-{\aa}ngstr\"{o}m grids (Fig. 1)\footnote{Concurrent with this work, a related preprint couples neural cDFT with machine-learned interatomic potentials to screen CO$_2$ capture in MOFs~\citep{bui2026characterizing}.}. To prevent the network from fitting sampling noise shared between GCMC-sampled inputs and targets, we pair the input density from one half of each simulation run with the target from the other, decorrelated half. The resulting independent-noise direct-correlation loss yields consistent cDFT solver convergence across nanoporous crystals. We keep solves stable in cold, near-saturated pores by fine-tuning the operator with penalties on fixed-point stability and compressibility. Across held-out MOFs, CAGE reproduces GCMC density profiles from 110 to 500 K more closely than PC-SAFT DFT, with a mean error that is 1.9 to 3.5 times lower. Across isotherms from 0.001\,Pa to 1000\,MPa, it outperforms PC-SAFT DFT on loading, excess chemical potential and isosteric heat wherever the reference simulations are reliable.

\subsection*{Adsorbate densities from classical DFT}

In classical DFT, the one-body direct correlation functional $c_1(\mathbf r;[\rho],T)$ is the functional derivative of the excess free energy $\mathcal F_{\mathrm{exc}}([\rho],T)$,
\begin{equation}
  c_1(\mathbf r;[\rho],T) = -\beta\,\frac{\delta\mathcal F_{\mathrm{exc}}([\rho],T)}{\delta\rho(\mathbf r)},
  \label{eq:c1}
\end{equation}
with $\beta = 1/k_BT$. It captures the contribution of all fluid--fluid interactions to the grand canonical equilibrium density
\begin{equation}
  \rho(\mathbf r) = \Lambda^{-3}\exp\bigl[\beta\mu - \beta V_{\mathrm{ext}}(\mathbf r) + c_1(\mathbf r;[\rho],T)\bigr],
  \label{eq:el_density}
\end{equation}
with $V_{\mathrm{ext}}(\mathbf r)$ the framework--adsorbate potential, $\mu$ the chemical potential and $\Lambda$ the thermal de Broglie wavelength~\citep{evans1979nature,roth2010fmt} (Sec.~\ref{supp:classical_dft}).

Without fluid--fluid interactions, $c_1$ becomes zero, and Eq.~\eqref{eq:el_density} reduces to the density of an ideal gas in the framework, which the adsorbate approaches at low loading in the Henry regime~\citep{smit2008zeolites}. At higher loading, $-k_BT\,c_1(\mathbf r)$ acts as an effective potential that the surrounding adsorbate exerts on a molecule at $\mathbf r$~\citep{evans1979nature}. Because $c_1(\mathbf r;[\rho],T)$ depends on the density around $\mathbf r$, Eq.~\eqref{eq:el_density} has to be solved self-consistently. For any unseen framework $V_{\mathrm{ext}}(\mathbf r)$, fixed-point iteration of Eq.~\eqref{eq:el_density} from an initial guess yields the equilibrium density $\rho(\mathbf r)$ (Fig.~\ref{fig:method}a, dashed arrow; Sec.~\ref{supp:solver}).

\subsection*{Architecture and continuous radial convolutions}

CAGE is a neural operator~\citep{kovachki2023neural,pan2025neural,yang2025operator} that maps a fluid density field $\rho$ on a periodic unit cell $\mathcal V$, at temperature $T$, to an approximation $c_1^\theta(\mathbf r;[\rho],T)$ of the one-body direct correlation functional. To parametrise $c_1^\theta$, CAGE uses a periodic three-level U-Net~\citep{ronneberger2015unet}, a standard multi-scale convolutional architecture that coarsens feature grids across progressively larger spacings before upsampling back to the original resolution (Fig.~\ref{fig:method}a).

At each voxel, a point-wise multilayer perceptron (MLP) first maps the density $\rho(\mathbf r)$ and the reduced temperature $T^*$ to a feature field $\mathbf h(\mathbf r)$ with 64 channels. Sixteen convolutional blocks then update $\mathbf h(\mathbf r)$ across three resolution levels $\ell$ at full, half and quarter grid resolution. Following the U-Net design, skip connections pass fine-grid features directly from each coarsening stage to the matching upsampling stage to preserve sub-{\aa}ngstr\"{o}m detail. After the last block, a second point-wise MLP maps $\mathbf h(\mathbf r)$ to scalar $c_1^\theta(\mathbf r)$ at each voxel (Sec.~\ref{supp:cage_spec}).

Each block updates a feature field $\mathbf h(\mathbf r)$ with $C$ channels by convolving each channel $h_j$ with its own radial kernel $\kappa_j$, mixing the channels through a point-wise MLP and adding the result back to $\mathbf h(\mathbf r)$,
\begin{equation}
  u_j(\mathbf r) = \sum_{\lvert\mathbf r - \mathbf r'\rvert < R}\kappa_j(\lvert\mathbf r - \mathbf r'\rvert)\,h_j(\mathbf r') + b_j,
  \qquad
  \mathbf h(\mathbf r) \leftarrow \mathbf h(\mathbf r) + \mathrm{MLP}\bigl(\mathbf u(\mathbf r)\bigr),
  \label{eq:residual_block}
\end{equation}
where the sum runs over all periodic grid points $\mathbf r'$ within a cutoff radius $R$ of $\mathbf r$, with $\mathbf u(\mathbf r)$ the convolved channel vector, $b_j$ a learned bias and $\mathrm{MLP}$ a two-layer network mapping $C \to 4C \to C$ with SiLU activations~\citep{hendrycks2016gelu,elfwing2018silu} (Fig.~\ref{fig:method}b; Sec.~\ref{supp:cage_spec}). Through the addition in Eq.~\eqref{eq:residual_block}, each block learns a correction, or residual, to $\mathbf h(\mathbf r)$~\citep{he2016resnet}.
In a standard convolutional network, each kernel both aggregates over space and mixes information across channels. CAGE separates these two operations~\citep{chollet2017xception}: each channel is convolved with its own radial kernel, and a point-wise MLP then mixes the channels (Eq.~\eqref{eq:residual_block}). This cuts the parameter count 2.5-fold without degrading accuracy (Sec.~\ref{supp:dense_kernels}; Table~\ref{tab:dense_kernels}).

To operate on nanoporous crystals, each spatial kernel $\kappa_j$ in Eq.~\eqref{eq:residual_block} has to apply to unit cells of any size and shape, including non-orthogonal ones. To solve Eq.~\eqref{eq:el_density} numerically with DFT, $\rho(\mathbf r)$, $V_{\mathrm{ext}}(\mathbf r)$ and $c_1(\mathbf r;[\rho],T)$ are usually resolved on periodic grids that are uniform in fractional coordinates and therefore stretch and shear with the unit cell (Fig.~\ref{fig:method}c, variable spacing and triclinic shear).
On such grids, the physical length of a voxel step depends on the size and shape of the unit cell, so a kernel with learned weights per voxel offset can only represent an average over those lengths.
CAGE therefore uses continuous convolutions~\citep{liuschiaffini2024localized,ocampo2023disco,romero2022flexconv,schutt2017schnet,thomas2018tfn,weiler2018steerable} with radial kernels: each $\kappa_j$ is a continuous function of the physical distance $r = \lvert\mathbf r - \mathbf r'\rvert$, written as a learned linear combination of fixed radial basis functions (Fig.~\ref{fig:method}c, isotropic basis),
\begin{equation}
  \kappa_j(r) = \sum_{k=0}^{J_\ell-1} w_{jk}\,\frac{\phi_k(r)}{m_k},
  \quad
  \phi_k(r) = e^{-(r - k d_\ell)^2/d_\ell^2}\;\tfrac12\bigl[1 + \cos(\pi r/R)\bigr],
  \quad
  m_k = \sum_{\lvert\Delta\mathbf r\rvert < R}\phi_k(\lvert\Delta\mathbf r\rvert),
  \label{eq:basis}
\end{equation}
with $w_{jk}$ the learned weights of channel $j$, $J_\ell$ the number of Gaussians at resolution level $\ell$, $d_\ell = R/(J_\ell - 1)$ their spacing and $m_k$ the sum of $\phi_k$ over all voxel offsets $\Delta\mathbf r$ within $R$. Dividing by $m_k$ makes each term in the convolution an average of $h_j$ over a spherical shell, multiplied by $w_{jk}$, so its size does not scale with the number of voxels in the shell. This number of voxels in the shell depends on the grid spacing and grows as $r^2$ with the shell radius, so without the division the outer shells would outweigh the inner shells that have to capture the interactions of the repulsive core of the molecules (Table~\ref{tab:kernel_size}). An isotropic radial kernel is the simplest rotation-equivariant convolution for scalar fields and matches the scalar-to-scalar symmetry of $\rho \mapsto c_1$. We evaluate the periodic convolution in Eq.~\eqref{eq:residual_block} with fast Fourier transforms, matching the periodic boundary conditions of the crystal.

CAGE uses radial kernels that are both wide and finely resolved. We motivate this choice with two regimes of the confined fluid that govern $c_1(\mathbf r;[\rho],T)$ at different length scales. At the fine scale, molecules localised in highly attractive framework pockets appear as sharp density peaks. The peak density of a GCMC run, its largest voxel density, has a median of 0.85\,\AA$^{-3}$ across our dataset, so that the centre of mass of a molecule at such a peak is confined to a volume of about 1\,\AA$^3$ (Fig.~\ref{fig:method}c, localised peaks; Fig.~\ref{fig:density_distribution}). Such high and narrow peaks evoke strong responses in $c_1(\mathbf r)$ that are highly sensitive to the exact relative location of these peaks, so we choose a fine radial basis to model such responses. CAGE uses a Gaussian spacing of $d_0 = 0.045\sigma$ at the finest resolution level, or 0.17\,\AA\ for methane with Lennard--Jones diameter $\sigma = 3.72$\,\AA~\citep{martin2001dacnis,dubbeldam2004alkanes} (Sec.~\ref{supp:cage_spec}). On a threefold coarser grid with threefold wider Gaussians, the loading error of CAGE rises ninefold (Sec.~\ref{supp:grid_spacing}).

At the other scale, cumulative interactions with larger regions of mobile, closely packed molecules can evoke a similarly strong response in $c_1(\mathbf r)$ and favour a wide kernel range. Such regions appear as a smooth averaged density (Fig.~\ref{fig:method}c, dense fluid). CAGE uses a cutoff of $R = 1.5\sigma$, or 5.58\,\AA\ for methane (Sec.~\ref{supp:kernel_size}). This cutoff lies near the end of the first coordination shell of the Lennard--Jones liquid~\citep{toxvaerd2011coordination}. At full grid resolution, each kernel extends over a receptive field of roughly $3\times10^4$ voxels, much larger than that of a conventional convolutional kernel, typically around $3^3$ to $5^3$ voxels.

We compared CAGE with four individually tuned neural baselines, a Fourier neural operator (FNO)~\citep{li2021fno}, a localised neural operator (LocalNO)~\citep{liuschiaffini2024localized}, a local-window MLP in the style of \citet{sammuller2023neural} and a residual U-Net~\citep{gupta2023pdearena}, all trained and evaluated under one protocol on a 300\,K benchmark split from 10 to 1000\,MPa (Table~\ref{tab:architecture_comparison}). Of these architectures, only CAGE reduces the density error well below that of PC-SAFT DFT. CAGE reaches a relative density mean absolute error (MAE) of 4.77\,\%, against 17.7\,\% for PC-SAFT DFT and between 15.4 and 87.5\,\% for the four baselines (Sec.~\ref{supp:arch_comparison}).

\subsection*{Stable training from decorrelated GCMC histograms}

We train CAGE on 26,222 GCMC runs of single-site Lennard--Jones methane in 3,410 rigid frameworks from the CoRE MOF databases~\citep{chung2014core,zhao2025coremof}. The simulations span temperatures from 110 to 500\,K and fugacities from $10^{-3}$ to $10^{9}$\,Pa (Sec.~\ref{supp:reference_sims}). We sample ground-truth equilibrium densities by binning particle positions into 3D histograms on a periodic unit-cell grid with roughly 0.3\,\AA\ spacing. To construct training targets from GCMC density histograms $\rho(\mathbf r)$, we invert Eq.~\eqref{eq:el_density}, which gives $c_1(\mathbf r) = \ln(\Lambda^3\rho(\mathbf r)) - \beta\mu + \beta V_{\mathrm{ext}}(\mathbf r)$ (Eq.~\eqref{eq:c1_target}).

Training a neural operator directly on single GCMC histograms causes it to copy local sampling noise into its predicted $c_1^\theta$. Because $\mu$ and $V_{\mathrm{ext}}(\mathbf r)$ carry no sampling noise, every counting fluctuation in $\ln\rho(\mathbf r)$ from a finite GCMC run enters the target $c_1(\mathbf r)$ of Eq.~\eqref{eq:c1_target} unchanged. When the input density and the target come from the same GCMC histogram, they share identical statistical fluctuations at every voxel. A network trained with a plain mean squared error (MSE) loss on single histograms can therefore reduce its training loss by mapping sampling noise in $\ln\rho(\mathbf r)$ directly into $c_1^\theta(\mathbf r)$.

Copying local sampling noise into $c_1^\theta$ turns the iterative cDFT solver into a positive-feedback loop that diverges. To find the equilibrium density of an unseen framework, the solver iterates Eq.~\eqref{eq:el_density} by evaluating $c_1^\theta$ at the current density estimate $\rho$ and substituting it into the exponential on the right-hand side to obtain the next estimate. In an adsorption peak, an overestimated density increases local repulsion and lowers the true $c_1$, which pulls the next estimate back down. In contrast, because any fluctuation in $\ln\rho$ shifts the training target in Eq.~\eqref{eq:c1_target} in the same direction, a network that copies noise learns the opposite response and outputs a larger $c_1^\theta$ whenever $\rho$ is too high. Substituting that raised $c_1^\theta$ back into Eq.~\eqref{eq:el_density} pushes the density further from equilibrium on every iteration until the solver diverges (Sec.~\ref{supp:finetune_loss}). As a result, no fixed-point iteration converges for a CAGE model trained with plain MSE (Table~\ref{tab:training_objectives}).

To prevent the network from copying noise into $c_1^\theta$, the independent-noise direct-correlation (INDC) loss pairs an input density and a target $c_1$ from two decorrelated estimates of the equilibrium state and weights each voxel by its reduced input density,
\begin{equation}
  \mathcal L_{\mathrm{INDC}} = \sum_{\mathbf r}\rho^*_A(\mathbf r)\,\bigl[c_1^\theta(\mathbf r;[\rho_A],T) - c_{1,B}(\mathbf r)\bigr]^2,
  \label{eq:loss_direct}
\end{equation}
with $\rho_A$ and $\rho_B$ the two histograms, swapped randomly across training steps, $c_{1,B}$ the target from $\rho_B$ via Eq.~\eqref{eq:c1_target} and $\rho^*_A = \rho_A\sigma^3$. When noise fluctuations in $\rho_A$ and $\rho_B$ are uncorrelated, reproducing input noise from $\rho_A$ raises the squared error against $c_{1,B}$ and removes the reward for copying noise. Although running two separate GCMC simulations achieves strict independence directly, this also doubles the equilibration cost. We instead construct $\rho_A$ and $\rho_B$ from a single run by splitting recorded trajectories into first and second halves. Alternatively, when only the density histogram is saved, two decorrelated estimates can be formed by averaging over two disjoint groups of crystal symmetries (Sec.~\ref{supp:targets}). In addition to noise decorrelation, we weight the loss by $\rho^*_A$, which focuses training on dense adsorption peaks and downweights noisy dilute voxels. To constrain the downweighted dilute limit, we supplement training with analytic ideal-gas profiles paired with their exact low-density $c_1$, given to first order in density by convolving $\rho$ with the Mayer function $f_M(r) = e^{-\beta u(r)} - 1$ of the methane pair potential $u$ (Sec.~\ref{supp:targets}). 

The INDC loss changes plain MSE in two ways: the target $c_1$ is computed from an independent density estimate, $\rho_B$ rather than the input $\rho_A$, and each voxel is weighted by its reduced density. To separate the effects of the two changes, we compare plain MSE with a variant that uses independent targets without density weighting, a variant that uses density weighting without independent targets, and the full INDC loss. Each model is trained for 100 epochs with three seeds and evaluated on 1,065 held-out runs at 300\,K (Sec.~\ref{supp:protocol_300k}). Independent targets alone raise solver convergence from 0 to 94\,\% and cut the density error from 13.9 to 5.9\,\%. Density weighting alone leaves the solver unconverged on 98\,\% of runs. Combined with independent targets, density weighting lowers the density error further, from $5.9 \pm 0.4$ to $4.8 \pm 0.5$\,\%. Convergence is $99 \pm 1$\,\% with density weighting against $94 \pm 5$\,\% without, a difference within the variation between the three seeds (Table~\ref{tab:training_objectives}).

An additional fine-tuning loss is required to keep solver convergence high for cold, dense pores down to 110\,K. Near pore saturation at low temperature, the adsorbed fluid is nearly incompressible, which makes $c_1$ drop steeply as the chemical potential rises while $\rho$ hardly changes. Trained with the INDC loss alone, CAGE overestimates the compressibility in this regime and many solves do not converge (Tables~\ref{tab:saturation_regimes} and~\ref{tab:penalty_ablation}). We therefore fine-tune CAGE with two penalties added to the INDC loss, both evaluated at the GCMC density (Sec.~\ref{supp:finetune_loss}; Eq.~\eqref{eq:loss_ft}). The first keeps the fixed-point iteration stable by penalising predictions of $c_1$ that amplify small density errors from one iteration to the next (Sec.~\ref{supp:finetune_loss}; Eq.~\eqref{eq:loss_stab}). The second matches the predicted compressibility $(\partial\ln N/\partial\ln f)_T$ to its value from loading fluctuations measured in GCMC (Sec.~\ref{supp:finetune_loss}; Eq.~\eqref{eq:loss_ft}). On 24 isotherms at 119\,K, fine-tuning raises the share of converged states from 71.2 to 97.6\,\% (Sec.~\ref{supp:cold_dense}). Even after fine-tuning, CAGE still overestimates the compressibility near full pore filling (Table~\ref{tab:saturation_regimes}; Fig.~\ref{fig:c1_loading}).

\subsection*{Three-dimensional fluid structure and solver speed}

\begin{figure}
  \centering
  \captionsetup{font=small}
  \includegraphics[width=\textwidth]{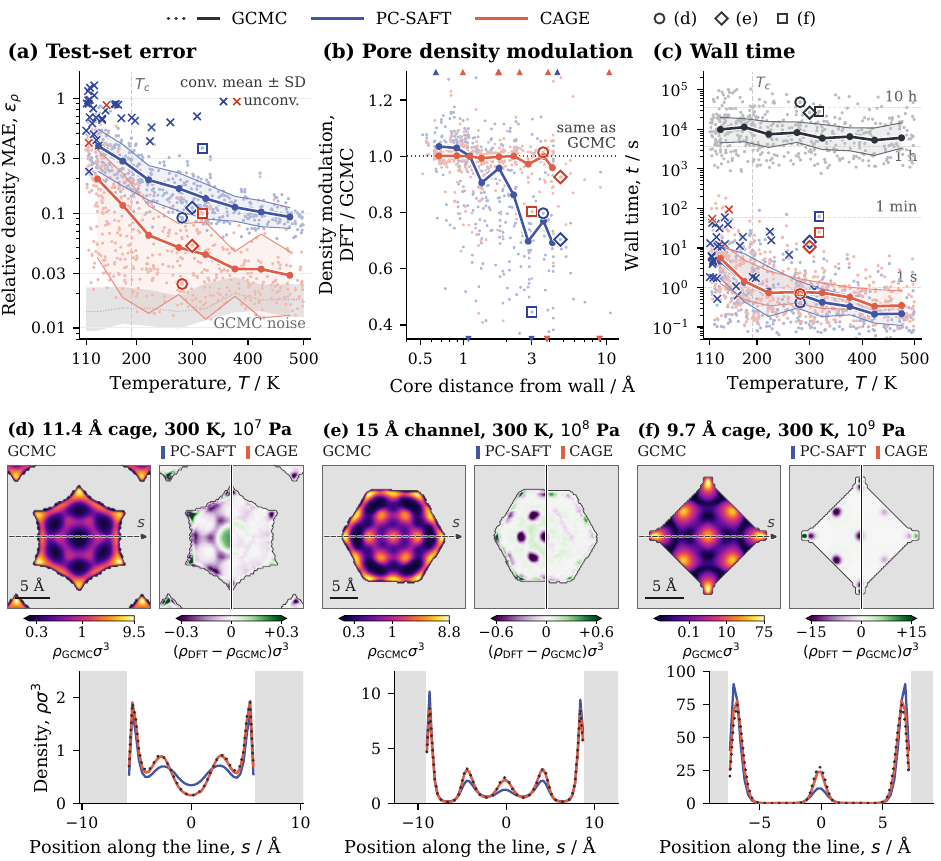}
  \caption{Equilibrium density accuracy, interior structure and convergence speed for Lennard--Jones methane in rigid CoRE MOF 2024 frameworks from 110 to 500\,K, comparing CAGE (red), PC-SAFT DFT (blue) and GCMC (black).
  (a) Relative density MAE $\epsilon_\rho$, Eq.~\eqref{eq:rel_density_error}, across 502 held-out runs in 327 frameworks. Dots show converged runs, crosses mark unconverged runs at their lowest-residual iteration and curves with shaded bands show binned means $\pm$ one standard deviation (SD) over converged runs. Vertical dashed lines in a and c mark the bulk critical temperature $T_c$, and the grey dotted curve and band show the median and interquartile range (IQR) of the GCMC sampling noise (Sec.~\ref{supp:scoring}).
  (b) DFT-to-GCMC ratio of interior density modulation $\mathrm{std}(\rho)/\mathrm{mean}(\rho)$, Eq.~\eqref{eq:modulation_ratio}, over converged solves, corrected for GCMC sampling variance, against the mean distance of interior voxels from the wall (Sec.~\ref{supp:scoring}). Solid curves show binned medians, edge triangles mark off-scale runs and open symbols in a and b locate the three 300\,K pores of d--f.
  (c) Wall time $t$ across the same 502 runs, including unconverged DFT runs marked by crosses, with binned medians and IQRs. DFT runs are timed on one NVIDIA RTX PRO 5000 Blackwell GPU, and GCMC runs use $1.2\times 10^6$ cycles on one AMD EPYC CPU core.
  (d--f) Cross-sections of three pores at 300\,K. Top panels show a central $\rho_{\mathrm{GCMC}}\sigma^3$ slice with the framework ($V_{\mathrm{ext}} > 0$) in grey (left) and a split error map $(\rho_{\mathrm{DFT}} - \rho_{\mathrm{GCMC}})\sigma^3$ comparing PC-SAFT DFT and CAGE (right). Bottom panels show density profiles along the dashed line $s$, with grey framework bands and dotted GCMC curves.}
  \label{fig:density_error}
\end{figure}

CAGE captures the strongly inhomogeneous density profiles of the confined fluid more accurately than PC-SAFT DFT across temperatures, at a comparable solver speed. We benchmark both functionals against GCMC density profiles across 502 runs in 327 held-out CoRE MOF 2024 frameworks~\citep{zhao2025coremof} from 110 to 500\,K and $10^{-3}$ to $10^{9}$\,Pa. Both functionals are solved by Anderson mixing~\citep{anderson1965mixing}, and by a Newton--Krylov solver where Anderson mixing does not converge (Sec.~\ref{supp:solver}). We score each converged solve by the relative density MAE $\epsilon_\rho$ summed over all voxels (Sec.~\ref{supp:scoring}; Eq.~\eqref{eq:rel_density_error}), excluding unconverged solves. PC-SAFT DFT is the analytical baseline throughout, since it is commonly used for adsorption in MOFs. We fit its parameters to the simulated Lennard--Jones methane (Sec.~\ref{supp:pcsaft}). We also compare with two analytical functionals derived specifically for the Lennard--Jones fluid, and both perform close to PC-SAFT DFT. On the runs where all four functionals converge, their mean density errors are 16.8 and 15.8\,\%, against 17.9\,\% for PC-SAFT DFT and 5.5\,\% for CAGE (Sec.~\ref{supp:lj_functionals}).

Across temperatures, the mean density error of CAGE is 1.9 to 3.5 times lower than that of PC-SAFT DFT, and its solves converge more reliably. Both functionals become more accurate as temperature rises. The mean $\epsilon_\rho$ of CAGE falls from 19.9\,\% at 110--150\,K to 2.9\,\% at 450--500\,K, while that of PC-SAFT DFT falls from 38.3 to 9.3\,\%. At the highest temperatures, the error of CAGE approaches the GCMC sampling-noise floor. Over all 502 runs, CAGE converges on 99.6\,\% of solves against 94.0\,\% for PC-SAFT DFT, with most failures below 150\,K (Fig.~\ref{fig:density_error}a). The rise in density errors and solver failures at lower temperatures is likely due to more prominent fluid--fluid attraction and denser, near-saturated pore filling.

PC-SAFT DFT smooths out fluid structure away from the walls, increasingly so in wider pores, while CAGE reproduces reference density variations throughout the pore interior. Near the walls, the external potential $V_{\mathrm{ext}}(\mathbf r)$ largely determines the density profile, whereas further inside the pore packing is governed by fluid--fluid interactions. Across converged solves, we evaluate the density modulation $\mathrm{std}(\rho)/\mathrm{mean}(\rho)$ over the pore interior, defined as voxels more than halfway from the wall ($V_{\mathrm{ext}} > 0$) to the pore centre, and plot its DFT-to-GCMC ratio against the mean distance from the wall. In narrow pores, where this interior lies close to the walls, both functionals match GCMC. As pores widen and the interior moves several {\aa}ngstr\"{o}ms from the wall, PC-SAFT DFT loses roughly a quarter of the density modulation seen in GCMC, while CAGE reproduces the GCMC modulation across all pore sizes (Fig.~\ref{fig:density_error}b). Cross-sections of three cubic pores at 300\,K show this smoothing directly. PC-SAFT DFT fills in the central trough at $10^7$\,Pa, damps the interior packing layers at $10^8$\,Pa and suppresses the sharp central peak at $10^9$\,Pa. CAGE closely tracks the GCMC peaks and troughs across all three pores, as shown in Fig.~\ref{fig:density_error}d--f.

CAGE is slower than PC-SAFT DFT on a GPU, by a median factor of 1.4, and outpaces GCMC on a single CPU core by a median of roughly 7,800 times. The median wall time is 0.91\,s for CAGE and 0.63\,s for PC-SAFT DFT, against 2.2\,h for a full GCMC run (Sec.~\ref{supp:reference_sims}). Each solve with either functional starts from the density profile of a first solve with fundamental measure theory (FMT), the analytical hard-sphere functional inside PC-SAFT DFT. The wall times include this first solve (Sec.~\ref{supp:solver}). Both functionals solve faster at higher temperatures, where fluid--fluid correlations are weaker and the solver needs fewer Anderson iterations (Fig.~\ref{fig:solver_iterations}). For CAGE, the binned median falls from 5.5\,s at 110--150\,K to 0.35\,s at 450--500\,K, and PC-SAFT DFT follows the same trend (Fig.~\ref{fig:density_error}c).

Because the convergence cost of a neural functional scales with network width and depth, a smaller CAGE network can trade accuracy for speed. We also train such a network, CAGE-slim, with 18 times fewer parameters. On the 300\,K benchmark, CAGE-slim solves 2.1 times faster than CAGE and 1.3 times faster than PC-SAFT DFT (Sec.~\ref{supp:arch_comparison}). In exchange, density error rises from $4.77 \pm 0.46$ to $7.48 \pm 1.50$\,\% and solver convergence drops from $99.1 \pm 0.6$ to $95.4 \pm 4.5$\,\% (Table~\ref{tab:architecture_comparison}).

\subsection*{Full isotherms and adsorption thermodynamics}

\begin{figure}
  \centering
  \captionsetup{font=small}
  \includegraphics[width=\textwidth]{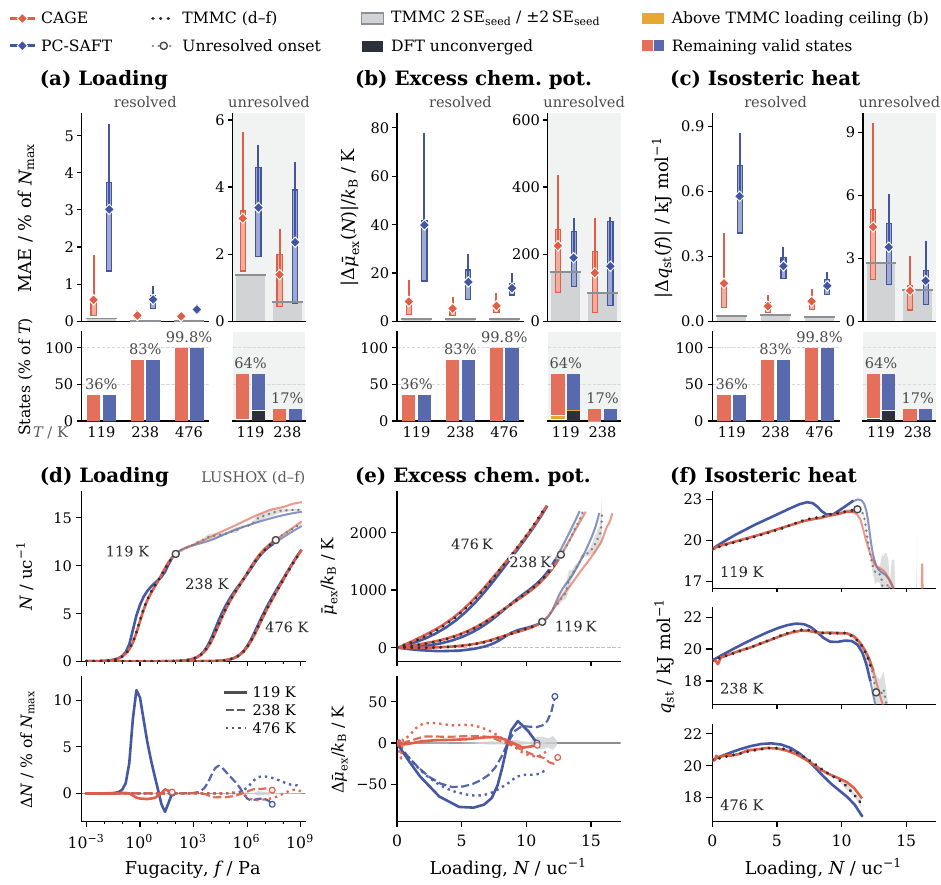}
  \caption{Errors of CAGE (red) and PC-SAFT DFT (blue) against TMMC for Lennard--Jones methane in 103 held-out frameworks at 119, 238 and 476\,K ($T^* = 0.75$, 1.5 and 3) and at 61 fugacities from $10^{-3}$ to $10^9$\,Pa.
  (a--c) Mean absolute error per framework, over the states where both functionals converge, in (a) loading as a percentage of $N_{\max}$, the TMMC loading at $10^9$\,Pa; (b) excess chemical potential $\bar\mu_{\mathrm{ex}}(N)$, Eq.~\eqref{eq:mu_ex}, compared at equal loading; and (c) isosteric heat $q_{\mathrm{st}}$, Eq.~\eqref{eq:q_st}, compared at equal fugacity. Each panel shows resolved states on the left and unresolved states on the right, on a separate axis with a larger range. Unresolved states start at the first fugacity where $2\,\mathrm{SE}_{\mathrm{seed}}$ of $\ln f(N)$, twice the standard error across TMMC seeds, exceeds 0.05. There are 15 unresolved states at 476\,K, which are not shown. Diamonds mark means, thick bars mark interquartile ranges and thin lines mark one standard deviation above the mean. Grey bars give the mean TMMC uncertainty $2\,\mathrm{SE}_{\mathrm{seed}}$. The strips below a--c indicate the percentage of states that are marked resolved and unresolved per temperature, where the functional does not converge in black and, in (b), where the loading exceeds the highest loading covered by TMMC in yellow.
  (d--f) The example framework \texttt{LUSHOX}, with TMMC as dotted black lines. (d) Loading $N$ per unit cell against fugacity and (e) $\bar\mu_{\mathrm{ex}}$ against loading. The lower panels show the deviation from TMMC, with solid, dashed and dotted lines for 119, 238 and 476\,K. (f) $q_{\mathrm{st}}$ against loading at each temperature. Open circles mark where TMMC becomes unresolved. Grey bands give $\pm 2\,\mathrm{SE}_{\mathrm{seed}}$ of TMMC.}
  \label{fig:isotherm_error}
\end{figure}

CAGE reproduces full adsorption isotherms, excess chemical potentials and isosteric heats closely wherever transition-matrix Monte Carlo (TMMC)~\citep{errington2003tmmc,siderius2013tmmc} references are reliable, and it cuts errors by a factor of 1.8 to 5.2 relative to PC-SAFT DFT. Across the full benchmark, CAGE also converges more reliably than PC-SAFT DFT. We evaluate both functionals along the isotherms of 103 held-out frameworks from 119 to 476\,K (Sec.~\ref{supp:solver}). In cold, near-saturated pores, TMMC sampling degrades so much that reference and functional errors become hard to separate. We therefore repeat the TMMC runs with different seeds and mark an isotherm unresolved from the first fugacity where the statistical uncertainty across these runs exceeds about 5\,\% in fugacity (Secs.~\ref{supp:tmmc} and~\ref{supp:scoring}). Most states are unresolved at the lowest temperature, 64\,\% at 119\,K, whereas almost none are unresolved at 476\,K (Fig.~\ref{fig:isotherm_error}a--c).

Where TMMC is resolved, CAGE tracks uptake, excess chemical potential and isosteric heat closely across all three temperatures. We define the excess chemical potential $\bar\mu_{\mathrm{ex}}(N)$ relative to an ideal gas in the same framework at the same loading $N$, so that framework binding cancels and only the fluid--fluid contribution remains (Secs.~\ref{supp:scoring} and~\ref{supp:tmmc}; Eq.~\eqref{eq:mu_ex}). We obtain the isosteric heat of adsorption $q_{\mathrm{st}}$ from the linear response of each converged density to perturbations in temperature and fugacity, without further solves (Secs.~\ref{supp:scoring} and~\ref{supp:solver_response}; Eq.~\eqref{eq:q_st}). We score each observable by its mean absolute error per framework over the resolved states where both functionals converge. Depending on temperature, mean loading errors of CAGE lie between 0.13 and 0.58\,\% of $N_{\max}$, the TMMC loading at $10^9$\,Pa (Fig.~\ref{fig:isotherm_error}a). Mean CAGE errors in $\bar\mu_{\mathrm{ex}}/k_B$ lie between 5.3 and 8.2\,K, less than 7\,\% of the temperature even at 119\,K (Fig.~\ref{fig:isotherm_error}b). Mean CAGE errors in $q_{\mathrm{st}}$ lie between 0.07 and 0.18\,kJ\,mol$^{-1}$ (Fig.~\ref{fig:isotherm_error}c).

The gain over PC-SAFT DFT in loading and $\bar\mu_{\mathrm{ex}}$ increases as the temperature decreases. At 476\,K, CAGE lowers the error by a factor of 2.4 in loading, 2.2 in $\bar\mu_{\mathrm{ex}}$ and 1.8 in $q_{\mathrm{st}}$. At 119\,K, these factors are 5.2, 4.9 and 3.3. As the temperature decreases, fluid--fluid attraction becomes larger relative to $k_B T$, making the limits of the weighted-density approximation of PC-SAFT DFT more apparent.

In the example framework \texttt{LUSHOX}, the isotherm at 119\,K shows how a deviation in $\bar\mu_{\mathrm{ex}}$ grows into a large error in uptake (Fig.~\ref{fig:isotherm_error}d--e). At low loading, both functionals agree with TMMC. As the pores fill, PC-SAFT DFT falls increasingly below TMMC in $\bar\mu_{\mathrm{ex}}$. Its fluid--fluid contribution makes increasing the loading too favourable, and the isotherm rises too early. At low and intermediate loading, PC-SAFT DFT also overestimates $q_{\mathrm{st}}$, the heat released per added molecule. Together with the deviation in $\bar\mu_{\mathrm{ex}}$, this is consistent with a net fluid--fluid interaction that is too attractive. CAGE, in contrast, follows TMMC in all three observables at all three temperatures, up to the fugacity where TMMC becomes unresolved (Fig.~\ref{fig:isotherm_error}d--f).

In unresolved states at 119 and 238\,K, TMMC uncertainty is too large to rank the functionals cleanly. Still, CAGE also tends to overfill the narrowest pores near saturation. At 119\,K, its loading exceeds the highest loading covered by TMMC in 9.4\,\% of unresolved states, compared with 0.35\,\% for PC-SAFT DFT (Fig.~\ref{fig:isotherm_error}b). These states are most frequent in the narrowest pores, where cavities are one or two methane diameters wide (Fig.~\ref{fig:pore_size_dependent_error}; Sec.~\ref{sec:si_pore_size_error}). Once a pore is full, raising the fugacity should add almost no methane, yet the CAGE loading keeps rising. On the 170 held-out GCMC runs closest to saturation, fine-tuned CAGE still overestimates this response, the confined compressibility $(\partial\ln N/\partial\ln f)_T$, roughly sevenfold (Sec.~\ref{supp:cold_dense}; Table~\ref{tab:saturation_regimes}).

Across both regimes, CAGE converges more reliably than PC-SAFT DFT. Over all 18,849 states, CAGE converges on 99.3\,\% and PC-SAFT DFT on 94.8\,\%. In the cold unresolved states at 119\,K, CAGE does not converge on 3\,\% of states and PC-SAFT DFT on 23\,\% (Fig.~\ref{fig:isotherm_error}a,b; Table~\ref{tab:isotherm_convergence}).

\FloatBarrier
\section*{Discussion}

CAGE shows that a single neural operator for $c_1$, trained on decorrelated GCMC histograms with localised radial convolutions, generalises across unseen, non-orthogonal frameworks from 110 to 500\,K and $10^{-3}$ to $10^{9}$\,Pa. Relative to PC-SAFT DFT, its main gain is that it captures the strongly inhomogeneous density profiles of the confined fluid more accurately, with mean and median density errors 2.4 and 3.8 times lower across converged solves (Fig.~\ref{fig:density_error}a). This gain is clearest in the pore interior, where the packing of the fluid is governed by fluid--fluid interactions rather than by the framework. There, CAGE reproduces the density modulation seen in GCMC, whereas the weighted-density treatment of dispersion in PC-SAFT DFT smooths it out (Fig.~\ref{fig:density_error}b). This improvement in capturing the fluid--fluid correlations more accurately translates to errors in loading, excess chemical potential and isosteric heat that are 1.8 to 5.2 times lower in resolved states (Fig.~\ref{fig:isotherm_error}a--c). At a median cost 1.4 times that of PC-SAFT DFT (Fig.~\ref{fig:density_error}c), CAGE makes it possible to screen full isotherms and heats of adsorption at close to the cost of an analytical functional.

Low-temperature saturation in the smallest pores remains CAGE's main limitation. In this near-incompressible regime, $c_1$ is highly sensitive to small differences in $\rho$, so fitting $c_1$ on equilibrium density profiles alone with the INDC loss barely constrains the repulsive response (Sec.~\ref{supp:saturation}). Although fine-tuning with stability and compressibility penalties raises low-temperature solver convergence, CAGE still overestimates confined compressibility and overfills narrow cavities (Sec.~\ref{supp:cold_dense}; Fig.~\ref{fig:pore_size_dependent_error}). This limitation could be mitigated by $\Delta$-learning, in which an analytical hard-sphere functional, such as fundamental measure theory, supplies the excluded-volume repulsion directly and the network predicts only a correction to $c_1$ that varies more smoothly with $\rho$. In this work, however, we investigate what can be achieved without such a reference functional, since constructing a suitable one becomes less straightforward when extending neural functionals for adsorption to more complex molecules.

We restrict this study to single-site Lennard--Jones methane in rigid metal-organic frameworks, though the trained operator should extend to other rigid hosts. In exact cDFT, the functional $c_1(\mathbf r;[\rho],T)$ depends on the fluid--fluid interactions and temperature, independently of the framework's external potential~\citep{evans1979nature}. For the same fluid, CAGE should therefore transfer to zeolites, covalent-organic frameworks and other rigid nanoporous crystals studied with three-dimensional cDFT, provided confined density profiles remain similar to the training distribution.

\section*{Acknowledgements}

The authors would like to thank Pim de Haan, Jonas K\"ohler, Nicholas Gao and Felix Hanke for valuable discussions. J.~Dijkman acknowledges funding from the University of Amsterdam Data Science Centre.

\bibliographystyle{unsrtnat}
\bibliography{references}

\clearpage
\section{Supplementary Material}
\appendix
\setcounter{figure}{0}
\renewcommand{\thefigure}{S\arabic{figure}}
\renewcommand{\theHfigure}{supp.\arabic{figure}}
\setcounter{table}{0}
\renewcommand{\thetable}{S\arabic{table}}
\renewcommand{\theHtable}{supp.\arabic{table}}
\section{Train and reference simulations}
\label{supp:reference_sims}

Reference densities come from grand canonical Monte Carlo (GCMC) simulations of single-site Lennard--Jones methane in rigid metal-organic frameworks without partial charges. We use RASPA3 with continuous fractional component Monte Carlo (CFCMC) swap moves~\citep{ran2024raspa3}. Methane has $\sigma = 3.72$\,\AA\ and $\varepsilon/k_B = 158.5$\,K~\citep{martin2001dacnis,dubbeldam2004alkanes}, and we use the UFF4MOF force field~\citep{addicoat2014uff4mof,rappe1992uff} with Lorentz--Berthelot mixing for the interaction of methane with the framework. All pair interactions are truncated and shifted at 12\,\AA\ without tail corrections. At reservoir fugacity $f$, the chemical potential is $\beta\mu = \ln(\Lambda^3\beta f)$, with $\beta = 1/(k_B T)$ and $\Lambda$ the thermal de Broglie wavelength.

Each GCMC run starts from an empty framework and consists of $10^5$ initialisation, $10^5$ equilibration and $10^6$ production cycles, with $\max(20, N)$ trial moves per cycle with $N$ as the number of particles. We record $2\times10^5$ configurations, one every five production cycles. Configurations are binned onto a periodic unit-cell grid of about 0.3\,\AA\ spacing, and reference densities are averaged over the crystal symmetry operations of the framework (Sec.~\ref{supp:targets}). In the timing comparison of Fig.~\ref{fig:density_error}c, we count the complete GCMC wall time on one CPU core, with a median of 2.2\,h.

One dataset of GCMC runs supplies the training and test density profiles. The runs cover frameworks drawn from CoRE MOF 2014~\citep{chung2014core} and CoRE MOF 2024~\citep{zhao2025coremof}, at temperatures from 110 to 500\,K and fugacities from $10^{-3}$ to $10^{9}$\,Pa. The training split of these runs holds 26,222 runs in 3,410 frameworks, of which 764 come from CoRE MOF 2014 and 2,646 from CoRE MOF 2024. The 300\,K benchmark, on which we compare architectures and training objectives, uses a separate dataset of GCMC runs in CoRE MOF 2024 frameworks (Sec.~\ref{supp:protocol_300k}). For the full reference isotherms, we use transition-matrix Monte Carlo (TMMC) simulations on 103 held-out frameworks from the CoRE MOF 2014 test split (Sec.~\ref{supp:tmmc}). For training, we split each GCMC run into two decorrelated halves, either in time or across crystal symmetries (Sec.~\ref{supp:targets}).

To prevent structural leakage between training and test sets, we partition all frameworks jointly by crystal structure, so every test framework is checked for structural overlap against the training split (Sec.~\ref{supp:split}). Frameworks that share a Cambridge Structural Database refcode, match structurally in the StructureMatcher of pymatgen~\citep{ong2013pymatgen} or have nearly equal pointwise distance distributions~\citep{widdowson2022pdd} are assigned to the same split.

\subsection{Structural split}
\label{supp:split}

We split frameworks jointly across CoRE MOF 2014 and 2024 by crystal geometry so that duplicate or near-duplicate structures cannot span training and held-out sets.
Two frameworks are linked if they share a base refcode of the Cambridge Structural Database~\citep{groom2016csd}, match in the StructureMatcher of pymatgen~\citep{ong2013pymatgen} across the two databases, or have an earth mover's distance of at most 0.1\,\AA\ between their pointwise distance distributions (PDDs)~\citep{widdowson2022pdd}.
Connected groups are assigned intact to the training, validation or test split in an 80\,:\,10\,:\,10 ratio within each database.

\subsection{TMMC isotherms and their uncertainty}
\label{supp:tmmc}

We compute reference isotherms for the 103 held-out CoRE MOF 2014 frameworks (Fig.~\ref{fig:isotherm_error}) with parallel windowed transition-matrix Monte Carlo (TMMC)~\citep{errington2003tmmc,siderius2013tmmc} in RASPA3.
For each framework, we run three independent simulations with different random seeds at each of 118.875, 237.75 and 475.5\,K, with the same boxes and energy grids as GCMC and no CFCMC.
Each run splits $[0, N_{\mathrm{hi}}]$ into eight overlapping windows sampled by separate walkers, where $N_{\mathrm{hi}}$ is 1.2 times that framework's highest prior GCMC loading and one cycle per walker performs $\max(1, N_{\mathrm{hi}})$ trial moves.
Walkers run $2\times 10^{5}$ production cycles after $2\times 10^{5}$ equilibration cycles at the two lower temperatures, or after $2\times 10^{4}$ equilibration cycles at 475.5\,K.
At 118.875\,K, we exclude ten simulations in which windows fail to connect or walkers never visit $N = 0$ and 1, which leaves two or three valid seeds per framework.

Histogram reweighting of each seed's macrostate probability distribution $\Pi(N; f)$ up to $10^{12}$\,Pa yields its isotherm $\langle N\rangle(f)$, bounded above by the highest sampled loading up to $N_{\mathrm{hi}}$.
Averaging across the valid seeds gives the mean isotherm $\bar N(f)$, and we score $\bar\mu_{\mathrm{ex}}(N)$ (Eq.~\eqref{eq:mu_ex}) against its inverse $f_{\mathrm{TMMC}}(N)$.
This inverse extends up to the mean loading at $10^{12}$\,Pa, which we call the TMMC loading ceiling (Fig.~\ref{fig:isotherm_error}b).
Inverting each seed at the mean loading $\bar N$ of every target fugacity up to $10^{9}$\,Pa gives $\ln f(\bar N)$, whose standard error across seeds defines $\mathrm{SE}_{\mathrm{seed}}$ (Sec.~\ref{supp:scoring}).
For each seed, we compute the isosteric heat at fixed absolute loading (Eq.~\eqref{eq:q_st}) from the canonical mean potential energy $\langle U\rangle_N$~\citep{vlugt2008heat} via
\begin{equation}
  q_{\mathrm{st}} = RT - \frac{R}{k_B}\,\frac{\operatorname{cov}(\langle U\rangle_N, N)}{\operatorname{var}(N)} ,
  \label{eq:tmmc_qst}
\end{equation}
where $U$ is the total potential energy of the box and the covariance and variance are taken over $\Pi(N; f)$.
We average $q_{\mathrm{st}}$ across the valid seeds at each fugacity.

Near saturation at 118.875 and 237.75\,K, independent seeds share the same equilibration protocol and can therefore carry a systematic bias that $2\,\mathrm{SE}_{\mathrm{seed}}$ does not capture (Sec.~\ref{supp:scoring}).
Stalled insertions in dense pores can also keep walkers below $N_{\mathrm{hi}}$, so the TMMC loading ceiling can lie below the pore capacity.

\subsection{300~K benchmark}
\label{supp:protocol_300k}

All comparisons of architectures, kernel choices and training objectives at 300\,K share one protocol, the 300\,K benchmark. It uses GCMC runs in CoRE MOF 2024 frameworks at fugacities of $10^{7}$, $10^{8}$ and $10^{9}$\,Pa. The training split holds 7,913 runs in 2,745 frameworks and the test split holds 1,065 runs in 378 frameworks. We score all 1,065 test runs, converged or not, at the iterate with the smallest residual returned by the solver. Training settings are given in Sec.~\ref{supp:training}.

\subsection{Scoring}
\label{supp:scoring}

We measure density-profile accuracy in both the 300\,K benchmark and Fig.~\ref{fig:density_error} by the relative mean absolute error (MAE) against GCMC,
\begin{equation}
  \epsilon_\rho = \frac{\sum_{\mathbf r}\lvert\rho_{\mathrm{DFT}}(\mathbf r) - \rho_{\mathrm{GCMC}}(\mathbf r)\rvert}{\sum_{\mathbf r}\rho_{\mathrm{GCMC}}(\mathbf r)},
  \label{eq:rel_density_error}
\end{equation}
where the sums run over all voxels $\mathbf r$ of the unit cell. On CoRE MOF 2024 test runs, $\rho_{\mathrm{GCMC}} = (\rho_A + \rho_B)/2$ averages the densities $\rho_A$ and $\rho_B$ of the first and second half of the run. The GCMC noise floor,
\begin{equation*}
  \epsilon_{\rho,\mathrm{noise}} = \frac{\sum_{\mathbf r}\lvert\rho_A(\mathbf r) - \rho_B(\mathbf r)\rvert}{2\sum_{\mathbf r}\rho_{\mathrm{GCMC}}(\mathbf r)},
\end{equation*}
therefore estimates the uncertainty of the reference density $\rho_{\mathrm{GCMC}}$.

In Fig.~\ref{fig:density_error}, unlike in the 300\,K benchmark of Sec.~\ref{supp:protocol_300k}, we exclude unconverged solves from the error statistics and report convergence rates separately in the main text. We also omit multi-temperature test runs with fewer than one adsorbed molecule per unit cell on average, because GCMC noise dominates those dilute density profiles.

The pore interior in Fig.~\ref{fig:density_error}b consists of the voxels that lie farther from the framework wall than from the centre of the pore. We count a voxel as wall when $V_{\mathrm{ext}} > 0$, and as wall surface when at least one of its six face neighbours is not wall. For every voxel outside the wall, the wall distance $d_{\mathrm w}(\mathbf r)$ is the Euclidean distance from its centre to the centre of the nearest wall-surface voxel, taken over periodic images. The interior $\mathcal I$ is the set of voxels with $d_{\mathrm w}(\mathbf r) > d_{\max}/2$, where $d_{\max}$ is the maximum of $d_{\mathrm w}$ over the unit cell. The pore centre of the main text is therefore the position farthest from the wall in the whole unit cell. When a unit cell holds several pores, a narrower pore contributes only the voxels that pass the same threshold $d_{\max}/2$. The horizontal axis of Fig.~\ref{fig:density_error}b is the mean of $d_{\mathrm w}$ over $\mathcal I$.

On this interior, we compare the density modulation of DFT and GCMC after removing sampling noise from the GCMC value. The density modulation $\mathrm{std}_{\mathcal I}(\rho)/\mathrm{mean}_{\mathcal I}(\rho)$ is the standard deviation of the density over the voxels of $\mathcal I$ divided by its mean. As for the GCMC noise floor, we estimate the sampling error of $\rho_{\mathrm{GCMC}}$ by $(\rho_A - \rho_B)/2$. We subtract its mean square over $\mathcal I$ from the GCMC variance and plot the ratio
\begin{equation}
  \frac{\mathrm{std}_{\mathcal I}(\rho_{\mathrm{DFT}})\,/\,\mathrm{mean}_{\mathcal I}(\rho_{\mathrm{DFT}})}
       {\sqrt{\mathrm{std}_{\mathcal I}^2(\rho_{\mathrm{GCMC}}) - \mathrm{mean}_{\mathcal I}\bigl[(\rho_A - \rho_B)^2\bigr]/4}\;/\;\mathrm{mean}_{\mathcal I}(\rho_{\mathrm{GCMC}})}
  \label{eq:modulation_ratio}
\end{equation}
for every run on which the functional converges. In four of the 502 runs, the corrected GCMC variance under the square root is not positive, and we omit them.

The TMMC isotherm benchmark evaluates three reduced temperatures that bracket the bulk critical point of Lennard--Jones methane. The simulations run at $T^* = k_B T/\varepsilon = 0.75$, 1.5 and 3, where $\varepsilon/k_B = 158.5$\,K is methane's well depth, or 118.875, 237.75 and 475.5\,K, which lie below and above the bulk critical temperature near 189\,K (Sec.~\ref{supp:pcsaft}).

To separate reliable TMMC reference states from unreliable ones, we quantify reference uncertainty by the standard error across the $n = 2$ or $3$ valid TMMC seeds, $\mathrm{SE}_{\mathrm{seed}}(X) = \mathrm{sd}(X)/\sqrt n$, for each observable $X$ (Sec.~\ref{supp:tmmc}). We compute $\mathrm{SE}_{\mathrm{seed}}$ at fixed fugacity for the loading and the isosteric heat, and for the fugacity uncertainty we evaluate each seed's $\ln f(\bar N)$ at the mean loading $\bar N$ of each target fugacity. Along each isotherm, we find the lowest fugacity where $2\,\mathrm{SE}_{\mathrm{seed}}$ of $\ln f(N)$ exceeds 0.05, which corresponds to roughly 5\,\% uncertainty in fugacity. That state and all higher-fugacity states are marked unresolved, whereas all lower-fugacity states are marked resolved (Fig.~\ref{fig:isotherm_error}). Throughout this supplement, we reserve the terms resolved and unresolved for this criterion on the TMMC reference.

Across the TMMC isotherms of Fig.~\ref{fig:isotherm_error}, we likewise exclude unconverged solves from the error statistics and report convergence rates separately (Sec.~\ref{supp:solver}). We score loading, excess chemical potential and isosteric heat on states where both CAGE and PC-SAFT DFT converge and average the absolute error per framework within the resolved and unresolved regimes. Loading errors are evaluated at equal fugacity as $\lvert N_{\mathrm{DFT}} - N_{\mathrm{TMMC}}\rvert / N_{\max}$ and expressed as a percentage, where $N_{\max}$ is the TMMC loading at $10^9$\,Pa and that isotherm's temperature.

To isolate fluid--fluid interactions along an isotherm, we define the excess chemical potential $\bar\mu_{\mathrm{ex}}(N)$ per molecule relative to an ideal gas in the same framework at the same loading $N$. In the framework potential $V_{\mathrm{ext}}(\mathbf r)$, that ideal gas has fugacity $f_{\mathrm{id}}(N) = N/K_H$, with Henry constant $K_H = \beta\int_{\mathcal V}\mathrm d\mathbf r\, e^{-\beta V_{\mathrm{ext}}(\mathbf r)}$ integrated over the periodic unit cell $\mathcal V$. The excess chemical potential follows from integrating Eq.~\eqref{eq:el_density}, or equivalently Eq.~\eqref{eq:c1_target}, over the unit cell,
\begin{equation}
  \bar\mu_{\mathrm{ex}}(N) = k_B T \ln\frac{f(N)}{f_{\mathrm{id}}(N)}
  = k_B T \ln\frac{K_H f(N)}{N}
  = -k_B T \ln\bigl\langle e^{c_1(\mathbf r)}\bigr\rangle_{\mathrm{id}},
  \label{eq:mu_ex}
\end{equation}
where $\langle\,\cdot\,\rangle_{\mathrm{id}}$ is the spatial average weighted by the Boltzmann factor $e^{-\beta V_{\mathrm{ext}}(\mathbf r)}$. For a bulk fluid with $V_{\mathrm{ext}} = 0$, $\bar\mu_{\mathrm{ex}}$ reduces to the bulk excess chemical potential $\mu_{\mathrm{ex}}^{\mathrm b} = -k_B T c_1^{\mathrm b}$, with $c_1^{\mathrm b}$ the bulk value of the one-body direct correlation function.

We score excess chemical potential errors against TMMC at equal loading $N$ and exclude states whose predicted loading exceeds the TMMC loading ceiling. At each test fugacity $f_{\mathrm{DFT}}$, a DFT functional predicts a loading $N$, and we compare $f_{\mathrm{DFT}}$ with the TMMC fugacity $f_{\mathrm{TMMC}}(N)$ at that same loading. Because $f_{\mathrm{id}}(N)$ and $K_H$ cancel at equal loading in Eq.~\eqref{eq:mu_ex}, the excess chemical potential error equals the chemical potential difference $\Delta\bar\mu_{\mathrm{ex}}(N) = k_B T\ln[f_{\mathrm{DFT}}/f_{\mathrm{TMMC}}(N)] = \Delta\mu(N)$. When a functional predicts a loading above this ceiling, $\Delta\bar\mu_{\mathrm{ex}}$ cannot be computed. We exclude those states from the $\Delta\bar\mu_{\mathrm{ex}}$ statistics and report their share as ``above TMMC loading ceiling'' in Fig.~\ref{fig:isotherm_error}. No functional exceeds this ceiling at any resolved state (Sec.~\ref{supp:tmmc}).

The isosteric heat of adsorption $q_{\mathrm{st}}$ is defined by the temperature derivative of the fugacity at fixed absolute loading~\citep{vlugt2008heat},
\begin{equation}
  q_{\mathrm{st}} = R T^2 \Bigl(\frac{\partial \ln f}{\partial T}\Bigr)_N
  = -R T^2 \,\frac{(\partial N/\partial T)_f}{(\partial N/\partial \ln f)_T},
  \label{eq:q_st}
\end{equation}
with $R$ the molar gas constant. In DFT, we evaluate $q_{\mathrm{st}}$ by linear response around each converged density, where linearised fixed-point equations give the derivatives in Eq.~\eqref{eq:q_st} without extra equilibrium solves (Sec.~\ref{supp:solver}). In TMMC, we compute $q_{\mathrm{st}}$ from Eq.~\eqref{eq:tmmc_qst}.

\subsection{Voxel densities}
\label{supp:voxel_densities}

\begin{figure}[!ht]
  \centering
  \includegraphics[width=\textwidth]{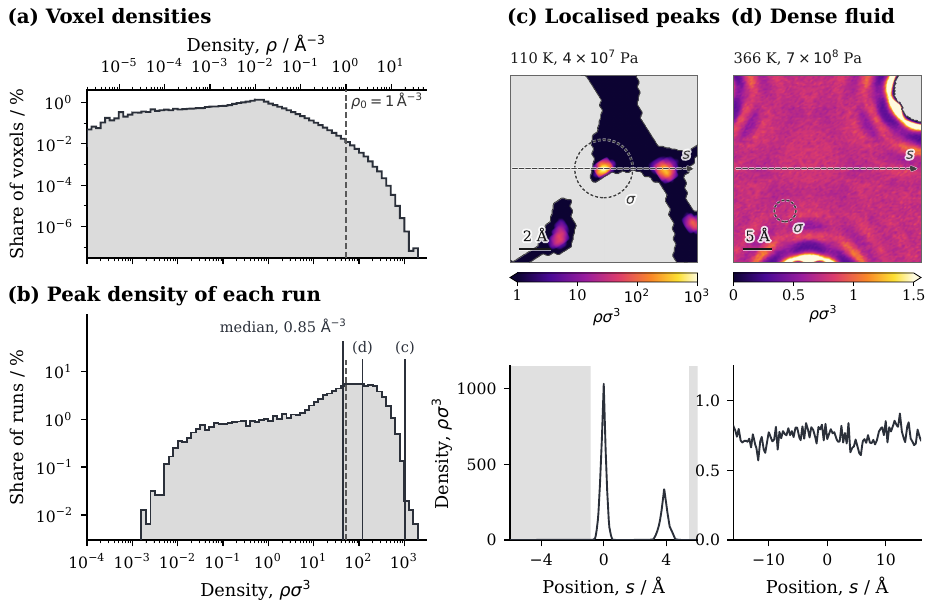}
  \caption{Voxel densities of the multi-temperature GCMC runs in CoRE MOF 2024 frameworks.
  (a) Histogram of the voxel density $\rho$ over 15,593 runs in 3,730 frameworks, a larger set that includes all runs of our dataset in CoRE MOF 2024 frameworks, in per cent of all voxels on a logarithmic axis, with ten bins per factor of ten in density. The top axis gives $\rho$ in \AA$^{-3}$ and the bottom axis, shared with (b), in units of $\sigma^{-3}$, with $\sigma = 3.72$\,\AA. The 74\,\% of voxels that hold no molecule are not shown, and the dashed line marks the scale $\rho_0 = 1$\,\AA$^{-3}$ of the network input (Sec.~\ref{supp:cage_spec}).
  (b) Histogram of the peak density of each run, defined as its largest voxel density, in per cent of all runs. Vertical lines mark the median of 0.85\,\AA$^{-3}$ and the runs of (c) and (d).
  (c) Density in a plane through the highest peak of a run at 110\,K and a fugacity of $4\times10^{7}$\,Pa, with the density along the dashed line $s$ below. Framework voxels, where $V_{\mathrm{ext}}/k_B > 3{,}000$\,K, are grey, and the dashed circle has the diameter $\sigma$ of one methane molecule.
  (d) Density in a plane through a wide pore of a run at 366\,K and $7\times10^{8}$\,Pa, which holds a dense fluid, with the density along $s$ below.}
  \label{fig:density_distribution}
\end{figure}

The voxel densities of the GCMC runs span several orders of magnitude. Fig.~\ref{fig:density_distribution}a shows their histogram for 15,593 simulations in 3,730 CoRE MOF 2024 frameworks. We define the peak density of a run as its largest voxel density. Across these runs, the peak density has a median of 0.85\,\AA$^{-3}$ ($\rho\sigma^3 = 44$) and a maximum of 31\,\AA$^{-3}$ ($\rho\sigma^3 = 1{,}600$), as shown in Fig.~\ref{fig:density_distribution}b.

\clearpage

\section{Classical DFT and excess free-energy functionals}
\label{supp:classical_dft}

In classical DFT, the equilibrium density profile $\rho(\mathbf r)$ of a fluid in an external potential $V_{\mathrm{ext}}(\mathbf r)$, at temperature $T$ and chemical potential $\mu$, minimises the grand-potential functional~\citep{evans1979nature,roth2010fmt}
\begin{equation}
  \Omega[\rho] = k_B T \int_{\mathcal V}\mathrm d\mathbf r\,\rho(\mathbf r)\bigl[\ln\bigl(\Lambda^3\rho(\mathbf r)\bigr) - 1\bigr]
  + \mathcal F_{\mathrm{exc}}([\rho],T)
  + \int_{\mathcal V}\mathrm d\mathbf r\,\rho(\mathbf r)\bigl[V_{\mathrm{ext}}(\mathbf r) - \mu\bigr],
  \label{eq:grand_potential}
\end{equation}
where $\mathcal V$ is the volume of the system and $\Lambda$ is the thermal de Broglie wavelength. The first term is the exact Helmholtz free energy of an ideal gas, the last term captures the interactions of the fluid with the external potential and the particle reservoir, and the excess free energy $\mathcal F_{\mathrm{exc}}([\rho],T)$ captures all fluid--fluid interactions. For a fluid adsorbed in a framework, $V_{\mathrm{ext}}(\mathbf r)$ is the framework--adsorbate potential and $\mathcal V$ is the periodic unit cell. Because $\mathcal F_{\mathrm{exc}}([\rho],T)$ depends on $V_{\mathrm{ext}}(\mathbf r)$ and $\mu$ only indirectly through $\rho(\mathbf r)$, the same functional applies to every framework~\citep{evans1979nature}.

Setting the functional derivative of $\Omega[\rho]$ with respect to $\rho(\mathbf r)$ to zero,
\begin{equation*}
  \frac{\delta\Omega[\rho]}{\delta\rho(\mathbf r)} = k_B T\ln\bigl[\Lambda^3\rho(\mathbf r)\bigr] + \frac{\delta\mathcal F_{\mathrm{exc}}([\rho],T)}{\delta\rho(\mathbf r)} + V_{\mathrm{ext}}(\mathbf r) - \mu = 0,
\end{equation*}
and solving for $\rho(\mathbf r)$ gives the equilibrium density
\begin{equation*}
  \rho(\mathbf r) = \Lambda^{-3}\exp\biggl[\beta\mu - \beta V_{\mathrm{ext}}(\mathbf r) - \beta\,\frac{\delta\mathcal F_{\mathrm{exc}}([\rho],T)}{\delta\rho(\mathbf r)}\biggr],
\end{equation*}
with $\beta = 1/(k_B T)$. The functional derivative of the excess free energy defines the one-body direct correlation functional,
\begin{equation*}
  c_1(\mathbf r;[\rho],T) = -\beta\,\frac{\delta\mathcal F_{\mathrm{exc}}([\rho],T)}{\delta\rho(\mathbf r)},
\end{equation*}
which gives Eq.~\eqref{eq:el_density}. Fluid--fluid interactions therefore enter the equilibrium density only through $c_1(\mathbf r;[\rho],T)$, which, like $\mathcal F_{\mathrm{exc}}([\rho],T)$, depends on the framework only through $\rho(\mathbf r)$.

\subsection{PC-SAFT DFT}
\label{supp:pcsaft}

PC-SAFT DFT~\citep{gross2001pcsaft,sauer2017pcsaftdft} models methane as one spherical segment per molecule and splits its excess free energy into two contributions, a hard-sphere repulsion and the fluid--fluid attraction, which PC-SAFT calls dispersion. For the hard-sphere repulsion functional, we use fundamental measure theory (FMT) in the antisymmetrised White Bear mark I formulation~\citep{roth2002whitebear,rosenfeld1997crossover}. FMT evaluates hard-core packing at the temperature-dependent effective hard-sphere diameter $d(T)$ of PC-SAFT~\citep{gross2001pcsaft}. Dispersion is treated with a weighted-density approximation that evaluates the dispersion free energy of bulk PC-SAFT~\citep{gross2001pcsaft} at a density $\bar\rho(\mathbf r)$ averaged uniformly over a sphere of radius $\psi d$, where the constant $\psi$ was fitted to experimental surface tensions of alkanes~\citep{sauer2017pcsaftdft}. The full excess free energy is
\begin{equation}
  \beta\mathcal F_{\mathrm{exc}}[\rho] = \beta\mathcal F_{\mathrm{FMT}}[\rho; d] + \int_{\mathcal V}\mathrm d\mathbf r\,\bar\rho(\mathbf r)\,a_{\mathrm{disp}}\bigl(\bar\rho(\mathbf r)\bigr),
  \qquad
  \bar\rho(\mathbf r) = \frac{3}{4\pi(\psi d)^3}\int_{\lvert\mathbf r - \mathbf r'\rvert \le \psi d}\mathrm d\mathbf r'\,\rho(\mathbf r'),
  \label{eq:pcsaft_rhobar}
\end{equation}
where $\beta\mathcal F_{\mathrm{FMT}}[\rho; d]$ is the hard-sphere FMT free energy at diameter $d$ and $a_{\mathrm{disp}}$ is the dispersion free energy per molecule of bulk PC-SAFT, in units of $k_B T$. In a uniform fluid, $\bar\rho = \rho$, so the functional recovers the PC-SAFT equation of state exactly. The averaging sphere has a radius of about 5\,\AA, or $1.3\sigma$ with $\sigma = 3.72$\,\AA\ the methane diameter.

PC-SAFT describes methane with two parameters, a segment diameter $\sigma_{\mathrm{PC}}$ and a dispersion energy $\varepsilon_{\mathrm{PC}}$, which we fit to the bulk excess chemical potential of the methane force field used in our GCMC reference simulations, from 110 to 500\,K. The fit gives $\sigma_{\mathrm{PC}} = 3.698$\,\AA\ and $\varepsilon_{\mathrm{PC}}/k_B = 146.41$\,K, with a critical temperature of 186.79\,K, compared with $189.39 \pm 0.07$\,K in simulation. We use this fit for all results in Figs.~\ref{fig:density_error} and~\ref{fig:isotherm_error}. For the 300\,K benchmark (Sec.~\ref{supp:protocol_300k}), we hold $\sigma_{\mathrm{PC}}$ at 3.72\,\AA\ and fit $\varepsilon_{\mathrm{PC}}/k_B = 144.42$\,K on bulk states at only 300\,K.

We evaluate PC-SAFT DFT on the same periodic unit-cell grid as CAGE with the GPU code of Ref.~\citep{stierleClassicalDensityFunctional2024a}. Because the reference code treats Cartesian unit cells only, we extend its Fourier-space grid to triclinic cells using the reciprocal-lattice wavevectors.

\subsection{Analytical functionals for the Lennard--Jones fluid}
\label{supp:lj_functionals}

PC-SAFT DFT uses a chain-molecule dispersion term whose universal constants were fitted to real alkanes~\citep{gross2001pcsaft}, whereas our simulated methane is a single Lennard--Jones site truncated and shifted at 12\,\AA\ (Sec.~\ref{supp:reference_sims}). To verify that PC-SAFT DFT is a fair baseline, we also benchmark two analytical Lennard--Jones functionals, a weighted-density approximation (WDA) and the first-order mean-spherical approximation (FMSA). Both improve on PC-SAFT DFT only in part and converge less often, and CAGE remains more accurate across nearly every resolved comparison.

Both functionals keep the White Bear mark I FMT hard-sphere term of Sec.~\ref{supp:pcsaft} for the repulsive part of the functional, evaluated at the Barker--Henderson diameter $d_{\mathrm{BH}}$ of the Lennard--Jones potential~\citep{barker1967liquids}. WDA replaces the uniform spherical average of PC-SAFT, Eq.~\eqref{eq:pcsaft_rhobar}, with a density $\tilde\rho(\mathbf r)$ weighted by the attractive pair potential. It evaluates a bulk attractive free energy per molecule at $\tilde\rho(\mathbf r)$ and multiplies it by the local density $\rho(\mathbf r)$ rather than the averaged one,
\begin{equation}
  \beta\mathcal F_{\mathrm{exc}}[\rho] = \beta\mathcal F_{\mathrm{FMT}}[\rho; d_{\mathrm{BH}}] + \int_{\mathcal V}\mathrm d\mathbf r\,\rho(\mathbf r)\,a_{\mathrm{att}}\bigl(\tilde\rho(\mathbf r)\bigr),
  \qquad
  \tilde\rho(\mathbf r) = \int\mathrm d\mathbf r'\,w(\lvert\mathbf r - \mathbf r'\rvert)\,\rho(\mathbf r'),
  \label{eq:wda}
\end{equation}
where $a_{\mathrm{att}}$ is the bulk excess free energy per molecule from uv-theory~\citep{vanwesten2021uvtheory,rehner2023feos}, in units of $k_B T$, minus the bulk free energy of hard spheres of diameter $d_{\mathrm{BH}}$, which $\mathcal F_{\mathrm{FMT}}$ already contains. The weight $w(r)$ is the attractive part of the Lennard--Jones pair potential $u(r)$ of our simulations, normalised to unit volume integral.

FMSA expands the attractive excess free energy to second order around the equilibrium bulk reservoir density $\rho_{\mathrm b}$~\citep{tang2004fmsa},
\begin{equation}
  \beta\mathcal F_{\mathrm{exc}}[\rho] = \beta\mathcal F_{\mathrm{FMT}}[\rho; d_{\mathrm{BH}}]
  + \beta\mu_{\mathrm{att}}\int_{\mathcal V}\mathrm d\mathbf r\,\Delta\rho(\mathbf r)
  - \frac{1}{2}\int_{\mathcal V}\mathrm d\mathbf r\int\mathrm d\mathbf r'\,c_{\mathrm{att}}(\lvert\mathbf r - \mathbf r'\rvert)\,\Delta\rho(\mathbf r)\,\Delta\rho(\mathbf r'),
  \label{eq:fmsa}
\end{equation}
up to an additive constant, with $\Delta\rho(\mathbf r) = \rho(\mathbf r) - \rho_{\mathrm b}$. Here $\mu_{\mathrm{att}}$ and $c_{\mathrm{att}}(r)$ are the attractive contributions to the bulk excess chemical potential and pair direct correlation function in the first-order mean-spherical approximation~\citep{tang2004fmsa,tang2003fmsa}.

As in Sec.~\ref{supp:pcsaft}, we fit $\sigma$ and $\varepsilon/k_B$ of each excess functional to bulk $\beta\mu_{\mathrm{ex}}$ from 110 to 500\,K. The fits give $\sigma = 3.733$\,\AA\ and $\varepsilon/k_B = 147.94$\,K for WDA, and $\sigma = 3.701$\,\AA\ and $\varepsilon/k_B = 163.86$\,K for FMSA.

We run both functionals on the 502 density runs (Fig.~\ref{fig:density_error}) with the 300\,K benchmark settings of PC-SAFT DFT (Table~\ref{tab:solver_settings}) and on the isotherms of the 103 frameworks (Fig.~\ref{fig:isotherm_error}) with the iteration budgets given in Sec.~\ref{supp:solver_settings}, and we exclude unconverged solves from the error averages. CAGE and PC-SAFT DFT are solved with the same 300\,K benchmark settings in the density results.

\begin{figure}[!ht]
  \centering
  \captionsetup{font=small}
  \includegraphics[width=\textwidth]{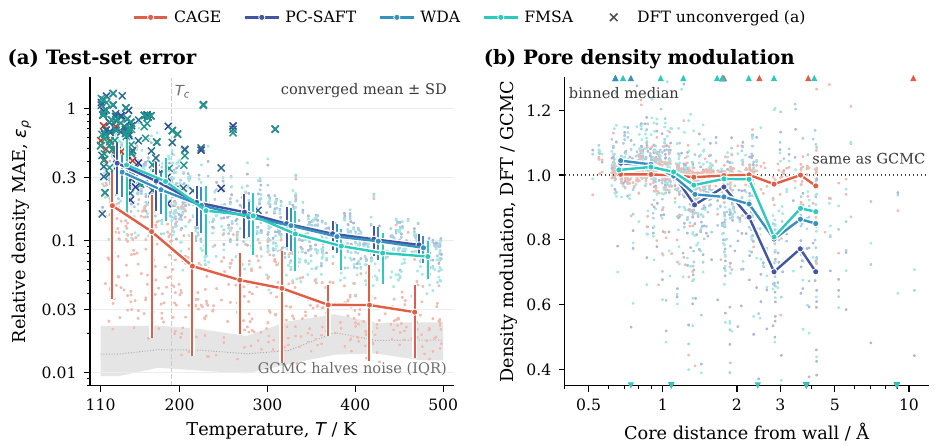}
  \caption{Density errors of CAGE, PC-SAFT DFT, WDA and FMSA on the 502 runs of Fig.~\ref{fig:density_error}, solved with the 300\,K benchmark settings of Table~\ref{tab:solver_settings}.
  (a) Relative density MAE $\epsilon_\rho$, Eq.~\eqref{eq:rel_density_error}, showing means and SDs over each method's converged runs binned over 110 to 150\,K and in 50\,K steps thereafter, with lower bars truncated at each bin minimum and methods offset in $T$. Crosses mark unconverged lowest-residual iterates, the dashed line marks $T_c$ and the grey band gives the GCMC noise median and IQR.
  (b) DFT-to-GCMC ratio of interior density modulation $\mathrm{std}(\rho)/\mathrm{mean}(\rho)$ (Fig.~\ref{fig:density_error}b) against mean wall distance, with binned medians and off-scale edge triangles.}
  \label{fig:lj_density_error}
\end{figure}

In confined density profiles, WDA and FMSA improve only slightly on PC-SAFT DFT, converge less often and still damp interior structure relative to CAGE. Both lower mean $\epsilon_\rho$ below PC-SAFT DFT in every temperature bin (Fig.~\ref{fig:lj_density_error}a). On the 409 runs where all four functionals converge, mean $\epsilon_\rho$ drops from 17.9\,\% for PC-SAFT DFT to 16.8\,\% for WDA and 15.8\,\% for FMSA, against 5.5\,\% for CAGE. Across all 502 runs, however, WDA converges on 428 and FMSA on 440, against 447 for PC-SAFT DFT and 493 for CAGE, with most failures below 200\,K. At mean wall distances above 1.5\,\AA, the median DFT-to-GCMC ratio of the density modulation rises from 0.84 for PC-SAFT DFT to 0.89 for WDA and 0.91 for FMSA, versus 0.99 for CAGE (Fig.~\ref{fig:lj_density_error}b).

\begin{figure}[p]
  \centering
  \captionsetup{font=small}
  \includegraphics[width=\textwidth]{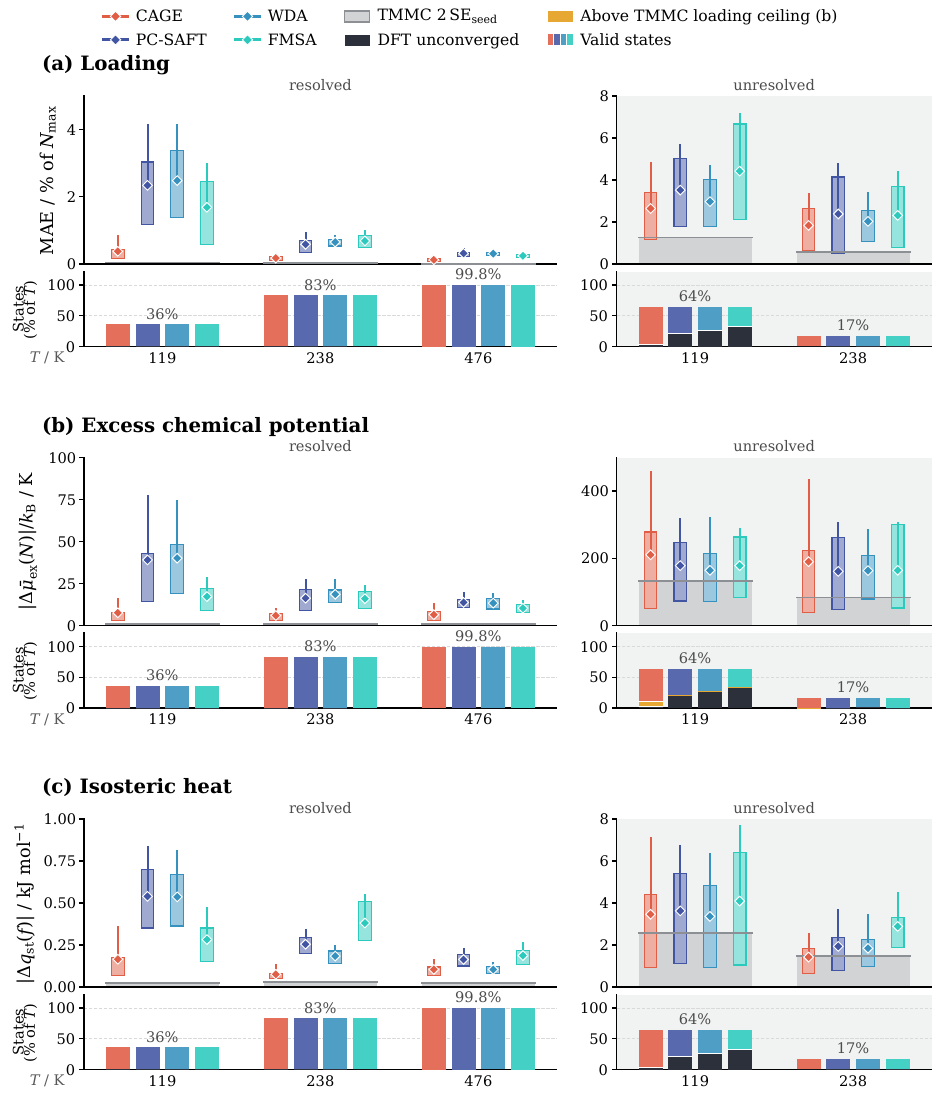}
  \caption{Isotherm errors of CAGE, PC-SAFT DFT, WDA and FMSA against TMMC on the 103 frameworks of Fig.~\ref{fig:isotherm_error}, omitting the 15 unresolved states at 476\,K.
  Mean absolute error per framework in (a) loading as a percentage of $N_{\max}$ at $10^9$\,Pa, (b) excess chemical potential $\lvert\Delta\bar\mu_{\mathrm{ex}}(N)\rvert/k_B$ in K, Eq.~\eqref{eq:mu_ex}, and (c) isosteric heat $\lvert\Delta q_{\mathrm{st}}(f)\rvert$ in kJ\,mol$^{-1}$, Eq.~\eqref{eq:q_st}.
  Diamonds mark means, boxes IQRs, lines one SD above the mean and grey bars mean TMMC uncertainty $2\,\mathrm{SE}_{\mathrm{seed}}$. States require all four methods to be valid, and all solves use the smaller iteration budgets of Sec.~\ref{supp:solver_settings}. CAGE and PC-SAFT values differ from Fig.~\ref{fig:isotherm_error}.
  Lower strips show valid states, unconverged states and, in (b), states exceeding the highest TMMC loading. In (c), three WDA states at 119\,K count as unconverged because the temperature derivative of $c_1$ is not finite.}
  \label{fig:lj_isotherm_error}
\end{figure}

On resolved isotherm states where all four functionals converge, neither Lennard--Jones functional improves consistently on PC-SAFT DFT, and CAGE outperforms all three everywhere except $q_{\mathrm{st}}$ at 476\,K (Fig.~\ref{fig:lj_isotherm_error}). At 119\,K, FMSA lowers mean loading error from 2.3 to 1.7\,\% of $N_{\max}$ and roughly halves PC-SAFT DFT's $\bar\mu_{\mathrm{ex}}$ and $q_{\mathrm{st}}$ errors, yet it is worst in loading and $q_{\mathrm{st}}$ at 238\,K and gives no $q_{\mathrm{st}}$ gain at 476\,K. WDA stays within 15\,\% of PC-SAFT DFT in loading and $\bar\mu_{\mathrm{ex}}$ at every temperature, and lowers the mean $q_{\mathrm{st}}$ error at 238 and 476\,K. Across all other resolved comparisons, CAGE stays 1.6 to 4.5 times below the lowest analytical error and matches WDA in $q_{\mathrm{st}}$ at 476\,K, as shown in Fig.~\ref{fig:lj_isotherm_error}c.

In unresolved states at 119\,K, all three FMT-based analytical functionals fail to converge more often than CAGE, and the large TMMC uncertainty prevents a reliable ranking of the errors. FMSA fails on 52\,\% of these states, WDA on 42\,\% and PC-SAFT DFT on 33\,\%, against 4\,\% for CAGE, while every functional fails on less than 2\,\% of resolved states.

\clearpage

\section{DFT solvers}
\label{supp:solver}

The equilibrium log-density $x(\mathbf r) = \ln\rho(\mathbf r)$ of Eq.~\eqref{eq:el_density} is a fixed point of the map $g$,
\begin{equation}
  g[x](\mathbf r) = \ln(\beta f) - \beta V_{\mathrm{ext}}(\mathbf r) + c_1\bigl(\mathbf r;[e^{x}],T\bigr),
  \qquad
  \mathcal R[x](\mathbf r) = g[x](\mathbf r) - x(\mathbf r),
  \label{eq:solver_map}
\end{equation}
with $f$ the fugacity of the reservoir, for which $\ln(\beta f) = \beta\mu - \ln\Lambda^3$. Each evaluation of $g$ requires one evaluation of $c_1$.

\subsection{Solver settings}
\label{supp:solver_settings}

We use one implementation of Anderson mixing (Sec.~\ref{supp:solver_anderson}) for CAGE, PC-SAFT DFT and the hard-sphere FMT pre-solve that initialises the density solves (Table~\ref{tab:solver_settings}). The density solves of Fig.~\ref{fig:density_error} and the isotherm sweeps of Fig.~\ref{fig:isotherm_error} share one setting for both functionals. This setting uses a mixing parameter $\alpha = 0.2$ and adds pseudo-transient Newton--Krylov (Sec.~\ref{supp:solver_newton}) as a second solver where Anderson mixing does not converge. Every solve uses the convergence criterion of Eq.~\eqref{eq:solver_norm}, and Table~\ref{tab:solver_settings} lists the iteration budgets.

We add the Newton--Krylov solver because both benchmarks contain cold, near-saturated states (Sec.~\ref{supp:saturation}), where Anderson mixing needs many hundreds of iterations or stalls (Fig.~\ref{fig:solver_iterations}). Newton--Krylov converges 8 of the 10 CAGE solves of Fig.~\ref{fig:density_error} that Anderson mixing leaves unconverged, and about half of such states along the isotherms of Fig.~\ref{fig:isotherm_error} (Table~\ref{tab:solver_outcomes}).

We do not start every solve with Newton--Krylov, because Anderson mixing is the cheaper solver at most states (Table~\ref{tab:solver_outcomes}). Along the isotherms of Fig.~\ref{fig:isotherm_error}, Anderson mixing typically converges a state in a few iterations, whereas Newton--Krylov needs tens of evaluations, and one Newton--Krylov evaluation takes almost twice as long as one Anderson iteration (Table~\ref{tab:solver_outcomes}).

Along an isotherm, we solve the states one by one and switch solvers only when the current solver does not converge a state. The other solver then continues from the lowest-residual density, and if it converges it also starts the following states, until it in turn does not converge a state. The sweep continues past states that neither solver converges (Sec.~\ref{supp:solver_isotherms}).

Some results in this supplement use other settings. The density solves of the 300\,K benchmark (Sec.~\ref{supp:protocol_300k}) use Anderson mixing alone (Table~\ref{tab:solver_settings}). These benchmark settings also apply to the density solves in Figs.~\ref{fig:lj_density_error}, \ref{fig:solver_iterations} and~\ref{fig:c1_loading} and Table~\ref{tab:saturation_regimes}. The isotherms in Figs.~\ref{fig:lj_isotherm_error}, \ref{fig:pore_size_dependent_error} and~\ref{fig:tight_pore_examples} and in the 24 frameworks of Sec.~\ref{supp:cold_dense} use both solvers with smaller iteration budgets: 200 Anderson iterations and 200 evaluations per Newton--Krylov pass.

\begin{table}[!ht]
  \centering
  \caption{Solver settings of Figs.~\ref{fig:density_error} and~\ref{fig:isotherm_error}, of the FMT pre-solve and of the 300\,K benchmark (Sec.~\ref{supp:protocol_300k}). All solves use Anderson history length $m = 10$ and tolerance $\mathrm{RMS} \le 10^{-3}$, Eq.~\eqref{eq:solver_norm}. Newton--Krylov budgets count functional and Jacobian--vector evaluations per pass.}
  \label{tab:solver_settings}
  \small\setlength{\tabcolsep}{5pt}
  \begin{tabular}{lcccc}
    \toprule
    & Figs.~\ref{fig:density_error} and~\ref{fig:isotherm_error} & FMT pre-solve & \multicolumn{2}{c}{300\,K benchmark} \\
    \cmidrule(lr){2-2}\cmidrule(lr){3-3}\cmidrule(lr){4-5}
    Setting & CAGE, PC-SAFT & & CAGE & PC-SAFT \\
    \midrule
    Initial guess & FMT / continuation & Ideal gas & FMT & FMT \\
    Mixing parameter $\alpha$ & 0.2 & 0.4 & 0.2 & 0.4 \\
    Anderson iteration budget & 1,500 & 5,000 & 1,500 & 5,000 \\
    Second solver & Newton--Krylov & none & none & none \\
    Newton--Krylov budget & 1,500 & -- & -- & -- \\
    Starting pseudo-time step $\delta_0$ & 0.1 & -- & -- & -- \\
    GMRES vectors per step & 60 & -- & -- & -- \\
    GMRES relative tolerance & 0.1 & -- & -- & -- \\
    \bottomrule
  \end{tabular}
\end{table}

\begin{table}[!ht]
  \centering
  \caption{Outcomes of the 502 density solves of Fig.~\ref{fig:density_error} and of the 18,849 states along the isotherm sweeps of Fig.~\ref{fig:isotherm_error}, by the solver that converges them. A density solve always starts with Anderson mixing, and along an isotherm the solver that converged the last state starts the next one (Sec.~\ref{supp:solver_isotherms}). The lower rows give the cost of the solves in the first two rows: Anderson iterations and Newton--Krylov evaluations, with each evaluation of the residual and each Jacobian--vector product counted as one. Newton--Krylov starts a state only after Anderson mixing has failed earlier in the sweep, so the two solvers are not compared on the same states. The last row is the wall time of one Newton--Krylov evaluation relative to one Anderson iteration, as the median over sweeps.}
  \label{tab:solver_outcomes}
  {\footnotesize\setlength{\tabcolsep}{3pt}%
  \begin{tabular}{@{}p{7.4cm}rrrr@{}}
  \toprule
  & \multicolumn{2}{c}{Fig.~\ref{fig:density_error}} & \multicolumn{2}{c}{Fig.~\ref{fig:isotherm_error}} \\
  \cmidrule(lr){2-3}\cmidrule(lr){4-5}
  Outcome & CAGE & PC-SAFT DFT & CAGE & PC-SAFT DFT \\
  \midrule
  Anderson mixing starts and converges & 492 & 445 & 16,655 & 14,327 \\
  Newton--Krylov starts and converges & -- & -- & 1,933 & 3,046 \\
  Anderson mixing stops, Newton--Krylov converges & 8 & 27 & 117 & 456 \\
  Newton--Krylov stops, Anderson mixing converges & -- & -- & 21 & 47 \\
  Unconverged & 2 & 30 & 123 & 973 \\
  \midrule
  All & 502 & 502 & 18,849 & 18,849 \\
  \midrule
  Anderson iterations, median (IQR) & 20 (11--53) & 26 (12--86) & 5 (3--14) & 3 (1--7) \\
  Newton--Krylov evaluations, median (IQR) & -- & -- & 55 (39--100) & 52 (25--89) \\
  Time per Newton--Krylov evaluation, in Anderson iterations & -- & -- & 1.9 & 1.8 \\
  \bottomrule
  \end{tabular}}
\end{table}

Most voxels sit inside framework atoms, where the density is practically zero. We therefore judge convergence only on the $N_{\mathrm{occ}}$ occupied voxels, those with a non-negligible starting density. A solve converges when the root-mean-square residual over these voxels satisfies
\begin{equation}
  \mathrm{RMS} = \sqrt{\frac{1}{N_{\mathrm{occ}}}\sum_{i=1}^{N_{\mathrm{occ}}}\bigl[g[x](\mathbf r_i) - x(\mathbf r_i)\bigr]^2} \le 10^{-3},
  \label{eq:solver_norm}
\end{equation}
which corresponds to roughly 0.1\,\% relative self-consistency error in density. Every solve returns its lowest-residual iterate, which is used whenever unconverged solves are scored.

\subsection{Single-state density solves}
\label{supp:solver_density}

\begin{figure}[!ht]
  \centering
  \includegraphics[width=\textwidth]{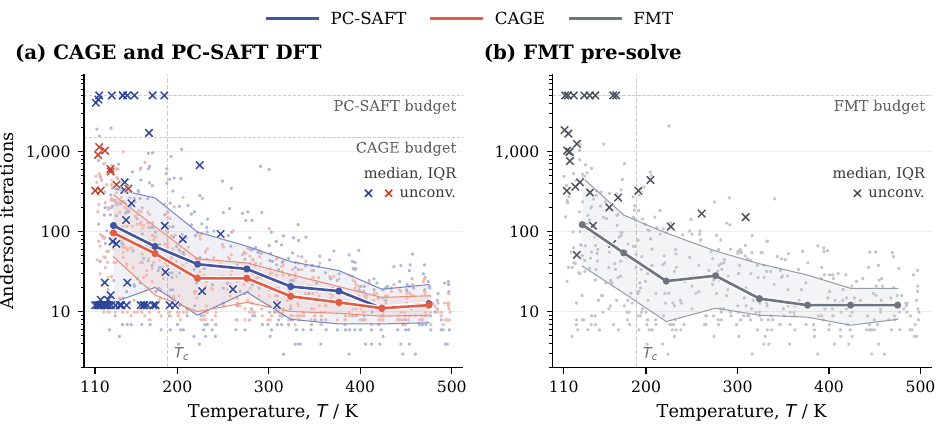}
  \caption{Anderson iterations against temperature for the 502 runs of Fig.~\ref{fig:density_error}, solved with the 300\,K benchmark settings of Table~\ref{tab:solver_settings} rather than the settings of Fig.~\ref{fig:density_error}.
  (a) Iterations until the solve stops for CAGE (red) and PC-SAFT DFT (blue). Dots show converged solves, crosses mark unconverged solves, and curves with shaded bands show medians and IQRs over all solves in each temperature bin. Horizontal dashed lines mark the iteration budgets and the vertical dashed line marks $T_c$.
  (b) The same for the FMT pre-solve.}
  \label{fig:solver_iterations}
\end{figure}

Density solves (Fig.~\ref{fig:density_error}; Sec.~\ref{supp:protocol_300k}) start from the density of a hard-sphere FMT pre-solve, which keeps CAGE near its training range and prevents PC-SAFT DFT from diverging in deep wells. Fig.~\ref{fig:solver_iterations} shows the Anderson iteration counts across temperature with the 300\,K benchmark settings.

\subsection{Isotherm sweeps}
\label{supp:solver_isotherms}

Along the isotherms of Fig.~\ref{fig:isotherm_error}, both functionals use identical settings (Table~\ref{tab:solver_settings}) and are solved at 61 rising fugacities from $10^{-3}$ to $10^9$\,Pa (Sec.~\ref{supp:tmmc}). Each sweep starts from the ideal-gas density, and each later state starts from a linear extrapolation of $\ln\rho$ in $\ln f$ through the last two states. The solver that converged the last state starts each state (Sec.~\ref{supp:solver_settings}), and the sweep continues past states that neither solver converges. Table~\ref{tab:isotherm_convergence} lists the unconverged states by temperature and TMMC regime.

\begin{table}[!ht]
  \centering
  \caption{Unconverged states along the isotherm sweeps of Fig.~\ref{fig:isotherm_error}, by temperature and TMMC regime (Sec.~\ref{supp:scoring}).
  Percentages are relative to the states in each row.}
  \label{tab:isotherm_convergence}
  \small
  \begin{tabular}{llrrr}
    \toprule
    & & & \multicolumn{2}{c}{Unconverged states} \\
    \cmidrule(lr){4-5}
    Temperature & TMMC regime & States & CAGE & PC-SAFT DFT \\
    \midrule
    119\,K & resolved & 2,252 & 5 (0.2\,\%) & 7 (0.3\,\%) \\
    & unresolved & 4,031 & 113 (2.8\,\%) & 915 (22.7\,\%) \\
    238\,K & resolved & 5,231 & 2 (0.04\,\%) & 2 (0.04\,\%) \\
    & unresolved & 1,052 & 3 (0.3\,\%) & 49 (4.7\,\%) \\
    476\,K & resolved & 6,268 & 0 & 0 \\
    & unresolved & 15 & 0 & 0 \\
    \midrule
    All & & 18,849 & 123 (0.7\,\%) & 973 (5.2\,\%) \\
    \bottomrule
  \end{tabular}
\end{table}

\subsection{Anderson mixing}
\label{supp:solver_anderson}

Damped Picard iteration, $x_{k+1} = x_k + \alpha\mathcal R[x_k]$ with mixing parameter $0 < \alpha \le 1$, is often used to solve the fixed-point equation $x = g[x]$, Eq.~\eqref{eq:solver_map}, in classical DFT~\citep{mairhofer2017numerics}. Anderson mixing~\citep{anderson1965mixing,mairhofer2017numerics} accelerates it by extrapolating from the last $m+1$ iterates $x_j$ and their residuals $\mathcal R_j = \mathcal R[x_j]$,
\begin{equation}
  \gamma_k = \operatorname*{arg\,min}_{\gamma}\bigl\lVert \mathcal R_k - \Delta\mathbf R_k\gamma\bigr\rVert^2,
  \qquad
  x_{k+1} = x_k + \alpha\mathcal R_k - \bigl(\Delta\mathbf X_k + \alpha\,\Delta\mathbf R_k\bigr)\gamma_k,
  \label{eq:solver_anderson}
\end{equation}
where the columns of $\Delta\mathbf X_k$ and $\Delta\mathbf R_k$ are the $m$ differences $x_{j+1} - x_j$ and $\mathcal R_{j+1} - \mathcal R_j$, with $m$ the history length (Table~\ref{tab:solver_settings}), and $\lVert\cdot\rVert$ is the $\mathrm{RMS}$ over the occupied voxels, as in Eq.~\eqref{eq:solver_norm}. Each iteration costs one evaluation of the functional.

\subsection{Pseudo-transient Newton--Krylov}
\label{supp:solver_newton}

Newton's method is another iterative method for the fixed-point equation $x = g[x]$. Anderson mixing extrapolates from the last iterates and their residuals (Sec.~\ref{supp:solver_anderson}), whereas Newton's method uses the derivative of the residual at the current iterate $x_k$. Each iteration approximates the residual to first order around $x_k$ and takes the step $d_k$ for which this approximation is zero,
\begin{equation}
  \mathcal R[x_k + d] \approx \mathcal R[x_k] - (\mathbf I - \mathbf J)\,d,
  \qquad
  (\mathbf I - \mathbf J)\,d_k = \mathcal R[x_k],
  \label{eq:solver_newton}
\end{equation}
with $\mathbf I$ the identity and $\mathbf J = \partial g/\partial x$ the Jacobian of $g$ at $x_k$. Newton's method converges fast close to a solution~\citep{kelley1995iterative}, but it can diverge far from one.

We therefore use pseudo-transient continuation~\citep{kelley1998ptc,knoll2004jfnk}, which takes short steps at first and lets them grow into Newton steps as the residual falls. This method follows the evolution $\mathrm d x/\mathrm d t = \mathcal R[x]$ in a fictitious time $t$, the pseudo-time, whose steady state is the equilibrium. Each iteration takes one pseudo-time step $\delta_k$, which adds a term $\mathbf I/\delta_k$ to the matrix of Eq.~\eqref{eq:solver_newton},
\begin{equation}
  \Bigl(\frac{1}{\delta_k}\mathbf I + \mathbf I - \mathbf J\Bigr)\,d_k = \mathcal R[x_k],
  \qquad
  x_{k+1} = x_k + d_k,
  \qquad
  \delta_{k+1} = \delta_k\,\frac{\lVert\mathcal R[x_k]\rVert}{\lVert\mathcal R[x_{k+1}]\rVert},
  \label{eq:solver_ptc}
\end{equation}
with $\lVert\cdot\rVert$ the $\mathrm{RMS}$ of Eq.~\eqref{eq:solver_norm}. For small $\delta_k$ the added term dominates and the step reduces to $\delta_k\mathcal R[x_k]$, a damped Picard step with mixing parameter $\alpha = \delta_k$ (Sec.~\ref{supp:solver_anderson}). For large $\delta_k$ the added term vanishes and the step becomes the Newton step of Eq.~\eqref{eq:solver_newton}. The last equation makes $\delta_k$ grow when the residual falls and shrink when it rises. We solve Eq.~\eqref{eq:solver_ptc} for $d_k$ by the generalised minimal residual method (GMRES)~\citep{saad1986gmres}. Table~\ref{tab:solver_settings} lists the GMRES settings and the starting pseudo-time step $\delta_0$.

\subsection{Linear response}
\label{supp:solver_response}

We compute the isosteric heat $q_{\mathrm{st}}$ of Figs.~\ref{fig:isotherm_error}c and~\ref{fig:lj_isotherm_error}c by linear response at each converged state of the isotherm sweeps (Sec.~\ref{supp:solver_isotherms}), without extra equilibrium solves. By Eq.~\eqref{eq:q_st}, $q_{\mathrm{st}}$ follows from two derivatives of the loading, $(\partial N/\partial\ln f)_T$ and $(\partial N/\partial T)_f$. The first also gives the compressibility $(\partial\ln N/\partial\ln f)_T = (\partial\ln N/\partial(\beta\mu))_T$, which we evaluate for CAGE at the GCMC density in the fine-tuning penalty (Sec.~\ref{supp:finetune_loss}) and in Table~\ref{tab:saturation_regimes} (Sec.~\ref{supp:cold_dense}). We compute both derivatives from the response of the equilibrium log-density $x$ to $\ln f$ and $T$. Differentiating $x = g[x]$, Eq.~\eqref{eq:solver_map}, at fixed $T$ and at fixed $f$ gives
\begin{equation}
  (\mathbf I - \mathbf J)\,\frac{\partial x}{\partial\ln f} = \mathbf 1,
  \qquad
  (\mathbf I - \mathbf J)\,\frac{\partial x}{\partial T} = \frac{\beta V_{\mathrm{ext}} - \mathbf 1}{T} + \left.\frac{\partial c_1}{\partial T}\right|_{x},
  \label{eq:solver_response}
\end{equation}
where $\mathbf I$ is the identity, $\mathbf J = (\partial g/\partial x)_{f,T}$ is the Jacobian and $\mathbf 1$ is a vector of ones. We evaluate the temperature derivative of $c_1$ at fixed density by a central finite difference. We solve each system by restarted GMRES~\citep{saad1986gmres}. Integrating $\rho\,\partial x/\partial\ln f$ and $\rho\,\partial x/\partial T$ over the unit cell $\mathcal V$ yields $(\partial N/\partial\ln f)_T$ and $(\partial N/\partial T)_f$.

\clearpage

\section{CAGE architecture and baselines}
\label{supp:architecture}

\subsection{Specification}
\label{supp:cage_spec}

CAGE is a periodic U-Net~\citep{ronneberger2015unet} with three resolution levels and 16 residual blocks that maps a unit-cell density grid and temperature to $c_1^\theta(\mathbf r)$ (Fig.~\ref{fig:method}a).
Its spatial convolutions build on the local integral kernel of LocalNO~\citep{liuschiaffini2024localized}, adapted to an isotropic Gaussian radial basis evaluated at the physical voxel offsets of each unit cell.

\paragraph{Input and lifting.}
CAGE operates on the fractional three-dimensional grid of any unit cell.
At each voxel $\mathbf r$, the two input channels are $\mathbf x(\mathbf r) = \bigl(\operatorname{asinh}[\rho(\mathbf r)/\rho_0],\ T^*\bigr)$ with $\rho_0 = 1$\,\AA$^{-3}$, shared with all four baselines in Sec.~\ref{supp:baselines}.
Here $\operatorname{asinh}$ is nearly linear well below $\rho_0$ and logarithmic above it. The crossover lies near the median peak density of a GCMC run, its largest voxel density (Fig.~\ref{fig:density_distribution}b).

A point-wise lifting multilayer perceptron (MLP) maps $\mathbf x(\mathbf r)$ at every voxel from 2 inputs through 128 hidden units with GELU~\citep{hendrycks2016gelu} to a feature field $\mathbf h(\mathbf r)$ with 64 channels,
\begin{equation}
  \mathbf h(\mathbf r) = \mathbf W_2\,\mathrm{GELU}\bigl(\mathbf W_1\,\mathbf x(\mathbf r) + \mathbf a_1\bigr) + \mathbf a_2.
  \label{eq:cage_lifting}
\end{equation}
Every learned linear map in CAGE has its own weights $\mathbf W$, bias $\mathbf a$ and no following activation unless written explicitly.

\paragraph{U-Net.}
The periodic U-Net updates $\mathbf h(\mathbf r)$ across three resolution levels $\ell = 0$, 1 and 2, at full, half and quarter grid resolution (Fig.~\ref{fig:method}a).
Channel counts double at each coarser level to $C_\ell = 64$, 128 and 256.
At encoder levels $\ell = 0$ and 1, two residual blocks update $\mathbf h(\mathbf r)$ and store a copy for the skip connection.
Uniform box pooling then coarsens each axis independently from $n$ to $n' = \lceil n/2\rceil$ intervals on $[0, 1)$, setting coarse interval $[j/n', (j+1)/n')$ to the overlap-weighted average of the fine intervals $[i/n, (i+1)/n)$ it covers.
For even $n$, box pooling averages blocks of $2\times2\times2$ fine voxels.
For odd $n$, where the voxels cannot be grouped in pairs, each coarse voxel is slightly narrower than two fine voxels, and all fine voxels still contribute with the same total weight.
A point-wise linear map then doubles the channels from $C_\ell$ to $C_{\ell+1}$.

At the quarter-resolution bottleneck ($\ell = 2$), four residual blocks update the field of 256 channels.
Each decoder step back to level $\ell$ halves the channels on the coarse grid with a point-wise linear map, then upsamples to the exact grid size of level $\ell$ by periodic trilinear interpolation at fractional voxel centres $(i + \tfrac12)/n$ across unit-cell faces.
Two residual blocks refine the upsampled field, and the saved encoder field from level $\ell$ is concatenated along the channels.
A point-wise linear map merges the $2C_\ell$ channels back to $C_\ell$, followed by two final residual blocks.

\paragraph{Output.}
A point-wise projection MLP maps the 64 output channels of the U-Net through 128 hidden units with GELU to one scalar per voxel, directly approximating $\varepsilon^{-1}\,\delta\mathcal F_{\mathrm{exc}}/\delta\rho(\mathbf r)$ without differentiating a free-energy functional.
Multiplying by $-\beta\varepsilon = -1/T^*$ supplies the $-\beta$ factor of Eq.~\eqref{eq:c1} and gives
\begin{equation}
  c_1^\theta(\mathbf r) = -\frac{1}{T^*}\Bigl[\mathbf W_2\,\mathrm{GELU}\bigl(\mathbf W_1\,\mathbf h(\mathbf r) + \mathbf a_1\bigr) + a_2\Bigr],
  \label{eq:cage_projection}
\end{equation}
with scalar bias $a_2$.
From lifting to projection, CAGE has 3.27 million trainable parameters.

\paragraph{Residual block.}
In each of the 16 residual blocks of Eq.~\eqref{eq:residual_block}, a depthwise radial convolution~\citep{chollet2017xception} convolves each channel $h_j$ independently with its own kernel $\kappa_j$ and bias $b_j$ to form $u_j(\mathbf r)$ (Fig.~\ref{fig:method}b).
A point-wise MLP then maps $\mathbf u(\mathbf r)$ at every voxel from $C_\ell$ through $4C_\ell$ hidden units back to $C_\ell$, applying SiLU activations~\citep{hendrycks2016gelu,elfwing2018silu} after both linear layers and adding the result to $\mathbf h(\mathbf r)$~\citep{he2016resnet},
\begin{equation}
  \mathbf h(\mathbf r) \leftarrow \mathbf h(\mathbf r) + \mathrm{SiLU}\Bigl(\mathbf W_2\,\mathrm{SiLU}\bigl(\mathbf W_1\,\mathbf u(\mathbf r) + \mathbf a_1\bigr) + \mathbf a_2\Bigr).
  \label{eq:cage_block}
\end{equation}
The blocks omit feature normalisation such as batch or group normalisation.

\paragraph{Radial kernel.}
Writing $\Delta\mathbf r = \mathbf r' - \mathbf r$ in Eq.~\eqref{eq:residual_block} for the periodic field $h_j$ with the radial basis of Eq.~\eqref{eq:basis} gives, on any orthogonal or non-orthogonal grid,
\begin{equation}
  u_j(\mathbf r) = \sum_{k=0}^{J_\ell-1}\frac{w_{jk}}{m_k}\sum_{\lvert\Delta\mathbf r\rvert<R}\phi_k(\lvert\Delta\mathbf r\rvert)\,h_j(\mathbf r + \Delta\mathbf r) + b_j,
  \qquad
  \Delta\mathbf r = \sum_{i=1}^{3} t_i\,\frac{\mathbf L_i}{n_i},
  \label{eq:cage_convolution}
\end{equation}
where $\mathbf t = (t_1, t_2, t_3) \in \mathbb Z^3$ runs over all integer offsets with $\lvert\Delta\mathbf r\rvert < R$, $\mathbf L_i$ are the three lattice vectors of the unit cell and $n_i$ is the grid size along axis $i$ at level $\ell$.
Dividing by $m_k = \sum_{\lvert\Delta\mathbf r\rvert<R}\phi_k(\lvert\Delta\mathbf r\rvert)$, the discrete volume of each basis shell in units of the voxel volume, gives every shell the same integrated weight $w_{jk}$ on orthogonal and non-orthogonal cells alike.
Omitting this normalisation raises the density error at the cutoff we use (Sec.~\ref{supp:kernel_size}).

All three levels share the cutoff $R = 1.5\sigma$, or 5.58\,\AA, with $J_\ell = 34$, 18 and 9 Gaussians at full, half and quarter resolution.
We test the cutoff in Sec.~\ref{supp:kernel_size}, dense kernels in Sec.~\ref{supp:dense_kernels} and the voxel spacing in Sec.~\ref{supp:grid_spacing}.

\subsection{Baseline architectures}
\label{supp:baselines}

We compare CAGE with four neural baselines: FNO~\citep{li2021fno}, LocalNO~\citep{liuschiaffini2024localized}, a residual U-Net~\citep{gupta2023pdearena} and Window-MLP, an MLP in the style of \citet{sammuller2023neural}.
Each uses a different spatial operator in place of the radial convolution of Eq.~\eqref{eq:cage_convolution}.

FNO, LocalNO and the residual U-Net take 11 channels at every voxel: the two inputs of CAGE and nine constants that describe the lattice, which are the lengths of the lattice vectors, the voxel spacings along them and the cosines of the angles between them.
Each of the three has weights tied to grid indices, Eqs.~\eqref{eq:fno_layer}--\eqref{eq:unet_conv}, so without these constants it cannot tell the size or shape of a unit cell.

\paragraph{FNO.}
FNO lifts the 11 input channels to a feature field $\mathbf h(\mathbf r)$ with a point-wise MLP as in Eq.~\eqref{eq:cage_lifting}, updates $\mathbf h(\mathbf r)$ in a stack of Fourier layers at full grid resolution and projects it to
\begin{equation}
  c_1^\theta(\mathbf r) = -\frac{1}{T^*}\,\mathrm{MLP}\bigl(\mathbf h(\mathbf r)\bigr),
  \label{eq:fno_output}
\end{equation}
with $\mathrm{MLP}$ the point-wise projection of Eq.~\eqref{eq:cage_projection}.
Each Fourier layer takes the fast Fourier transform (FFT) of the feature field over the grid, multiplies mode $\mathbf m$ by a learned complex matrix $\mathbf Q_{\mathbf m}$ of size $C \times C$ and transforms back,
\begin{equation}
  \mathbf h(\mathbf r) \leftarrow \mathrm{GELU}\Bigl(\mathrm{FFT}^{-1}\bigl[\mathbf Q_{\mathbf m}\,\mathrm{FFT}[\mathbf h]_{\mathbf m}\bigr](\mathbf r) + \mathbf W\,\mathbf h(\mathbf r) + \mathbf a\Bigr).
  \label{eq:fno_layer}
\end{equation}
The layer keeps the modes $\mathbf m$ of lowest frequency, 16 along each axis in the selected model (Table~\ref{tab:hparam_fno}), and a point-wise MLP follows in every layer.
Since each $\mathbf Q_{\mathbf m}$ belongs to a mode index of the grid, the same weights act on different wavelengths in different unit cells.

\paragraph{LocalNO.}
LocalNO keeps the lifting and projection of FNO, so $c_1^\theta(\mathbf r)$ again follows from Eq.~\eqref{eq:fno_output}.
Each layer adds two local terms to the Fourier term inside the GELU of Eq.~\eqref{eq:fno_layer},
\begin{equation}
  \frac{1}{\bar d}\sum_{\mathbf t \in \{-1,0,1\}^3} \mathbf D_{\mathbf t}\,\bigl[\mathbf h(\mathbf r + \Delta\mathbf r) - \mathbf h(\mathbf r)\bigr]
  \;+\; \sum_{k} \mathbf W_k \sum_{\lvert\Delta\mathbf r\rvert<R_{\mathrm L}} \psi_k(\Delta\mathbf r)\,\mathbf h(\mathbf r + \Delta\mathbf r),
  \label{eq:localno_terms}
\end{equation}
with $\Delta\mathbf r$ the voxel offset at integer index $\mathbf t$, as in Eq.~\eqref{eq:cage_convolution}, and $\mathbf D_{\mathbf t}$ and $\mathbf W_k$ learned $C \times C$ matrices.
The first term is a finite-difference stencil of $3\times3\times3$ voxels, divided by the mean voxel spacing $\bar d$ of the cell.
The second term is a local integral over a sphere of radius $R_{\mathrm L}$, $1.0\sigma$ in the selected model (Table~\ref{tab:hparam_localno}), in which each basis function $\psi_k$ of our three-dimensional implementation is a piecewise-linear radial function times a spherical harmonic.
We divide each $\psi_k$ by the sum of its absolute values over the voxel offsets within $R_{\mathrm L}$, as Eq.~\eqref{eq:cage_convolution} does with $m_k$.
Equation~\eqref{eq:cage_convolution} is then this local integral with isotropic Gaussians $\phi_k$ and a diagonal $\mathbf W_k$, which holds one weight $w_{jk}$ per channel.

\paragraph{Residual U-Net.}
The residual U-Net stacks periodic $3\times3\times3$ convolutions with GELU activations, CAGE's box pooling and periodic trilinear upsampling (Sec.~\ref{supp:cage_spec}), on four resolution levels in the selected model (Table~\ref{tab:hparam_unet}).
A residual block applies group normalisation (GN), GELU and a convolution twice and adds the result to its input,
\begin{equation}
  \mathbf h(\mathbf r) \leftarrow \mathbf W\,\mathbf h(\mathbf r) + \mathrm{Conv}\Bigl[\mathrm{GELU}\Bigl(\mathrm{GN}\bigl(\mathrm{Conv}\bigl[\mathrm{GELU}(\mathrm{GN}(\mathbf h))\bigr]\bigr)\Bigr)\Bigr](\mathbf r),
  \label{eq:unet_block}
\end{equation}
where $\mathbf W$ is the identity, or a point-wise linear map in blocks that change the number of channels.
Each convolution sums over the cube of $3\times3\times3$ voxels centred on a voxel, and a last convolution gives the output,
\begin{equation}
  \mathrm{Conv}[\mathbf h](\mathbf r) = \sum_{\mathbf t \in \{-1,0,1\}^3} \mathbf K_{\mathbf t}\,\mathbf h(\mathbf r + \Delta\mathbf r) + \mathbf a,
  \qquad
  c_1^\theta(\mathbf r) = -\frac{1}{T^*}\,\mathrm{Conv}\bigl[\mathrm{GELU}(\mathrm{GN}(\mathbf h))\bigr](\mathbf r),
  \label{eq:unet_conv}
\end{equation}
with a learned matrix $\mathbf K_{\mathbf t}$ for every offset $\mathbf t$.
The weights are tied to the voxel offsets $\mathbf t$, so the physical range of a kernel follows the voxel spacing of each cell.

\paragraph{Window-MLP.}
Window-MLP follows the approach of Samm\"uller et al.~\citep{sammuller2023neural}, in which an MLP predicts $c_1$ at a point from the density in a window around that point.
They use planar density profiles, and we extend the approach to three dimensions.
At each voxel $\mathbf r$, Window-MLP takes the temperature and the density at the points $\mathbf r'$ inside a spherical window of radius $R_{\mathrm w} = 6.0$\,\AA,
\begin{equation}
  c_1^\theta(\mathbf r) = \mathrm{MLP}\Bigl(\bigl\{\rho(\mathbf r')\bigr\}_{\lvert\mathbf r' - \mathbf r\rvert \le R_{\mathrm w}},\ T\Bigr),
  \label{eq:window_mlp}
\end{equation}
with both inputs transformed as in Sec.~\ref{supp:cage_spec}.
The first layer of this MLP computes 128 weighted sums of its inputs, with a separately learned weight for every point of the window, and the following layers use softplus activations (Table~\ref{tab:hparam_window_mlp}).
The window points $\mathbf r'$ lie on a fixed Cartesian grid in \AA, and we obtain $\rho(\mathbf r')$ from the voxels of each cell with trilinear interpolation weights, so Window-MLP does not need the nine lattice constants.

\subsection{Comparison with tuned baselines}
\label{supp:arch_comparison}

We train the four neural baselines of Sec.~\ref{supp:baselines} on our 300\,K benchmark of Sec.~\ref{supp:protocol_300k}.
Here, only CAGE and its smaller variant CAGE-slim reduce the density error well below PC-SAFT DFT (Table~\ref{tab:architecture_comparison}).
CAGE reaches 4.77\,\% and CAGE-slim reaches 7.48\,\%, against 17.7\,\% for PC-SAFT DFT and 15.4 to 87.5\,\% for the four tuned neural baselines.

CAGE-slim cuts the parameter count 18-fold to 0.179 million and solves faster than both CAGE and PC-SAFT DFT, at the cost of a higher error, a wider spread across seeds and a lower convergence rate of 95.4\,\% (Table~\ref{tab:architecture_comparison}).
It narrows the three U-Net levels to 16, 32 and 64 channels, uses 32 hidden units in the lifting and projection MLPs and reduces each of the two finer levels to three residual blocks, giving 10 blocks in total.

\begin{table}[!ht]
  \centering
  \caption{Performance of CAGE, CAGE-slim, the 300\,K PC-SAFT DFT fit and four tuned neural baselines on all 1,065 test runs at 300\,K (Sec.~\ref{supp:protocol_300k}).
  GCMC noise is $\epsilon_{\rho,\mathrm{noise}}$ (Sec.~\ref{supp:scoring}), density error is $\epsilon_\rho$, Eq.~\eqref{eq:rel_density_error}, and loading error is mean $\lvert N - N_{\mathrm{GCMC}}\rvert / N_{\mathrm{GCMC}}$.
  Neural metrics are mean $\pm$ standard deviation across three seeds, over all runs, converged or not.
  Time is mean DFT solve wall time per run on one NVIDIA RTX PRO 5000 Blackwell GPU, excluding the FMT pre-solve.}
  \label{tab:architecture_comparison}
  {\small%
  \begin{tabular}{lr*{4}{r@{\,}l}}
  \toprule
  & Params & \multicolumn{2}{c}{Density} & \multicolumn{2}{c}{Loading} & \multicolumn{2}{c}{Converged} & \multicolumn{2}{c}{Time} \\
  Model & / M & \multicolumn{2}{c}{error / \%} & \multicolumn{2}{c}{error / \%} & \multicolumn{2}{c}{/ \%} & \multicolumn{2}{c}{/ s} \\
  \midrule
  GCMC noise & -- & 1.82 & & \multicolumn{2}{c}{--} & \multicolumn{2}{c}{--} & \multicolumn{2}{c}{--} \\
  CAGE & 3.27 & 4.77 & {\scriptsize$\pm$\,0.46} & 0.323 & {\scriptsize$\pm$\,0.055} & 99.1 & {\scriptsize$\pm$\,0.6} & 3.16 & {\scriptsize$\pm$\,0.71} \\
  CAGE-slim & 0.179 & 7.48 & {\scriptsize$\pm$\,1.50} & 0.789 & {\scriptsize$\pm$\,0.670} & 95.4 & {\scriptsize$\pm$\,4.5} & 1.50 & {\scriptsize$\pm$\,0.11} \\
  LocalNO & 38.5 & 15.4 & {\scriptsize$\pm$\,2.6} & 2.26 & {\scriptsize$\pm$\,0.88} & 90.4 & {\scriptsize$\pm$\,8.1} & 4.58 & {\scriptsize$\pm$\,0.95} \\
  Window-MLP & 4.44 & 16.7 & {\scriptsize$\pm$\,0.9} & 0.940 & {\scriptsize$\pm$\,0.120} & 99.5 & {\scriptsize$\pm$\,0.3} & 1.45 & {\scriptsize$\pm$\,0.06} \\
  PC-SAFT DFT & -- & 17.7 & & 2.20 & & 97.0 & & 1.99 & \\
  FNO & 11.9 & 51.0 & {\scriptsize$\pm$\,3.4} & 10.3 & {\scriptsize$\pm$\,3.4} & 79.7 & {\scriptsize$\pm$\,2.9} & 8.44 & {\scriptsize$\pm$\,2.67} \\
  U-Net & 104 & 87.5 & {\scriptsize$\pm$\,47.2} & 72.2 & {\scriptsize$\pm$\,46.9} & 93.5 & {\scriptsize$\pm$\,1.4} & 23.8 & {\scriptsize$\pm$\,8.2} \\
  \bottomrule
  \end{tabular}}
\end{table}

CAGE and CAGE-slim use the architecture of Sec.~\ref{supp:cage_spec} and optimiser of Sec.~\ref{supp:training}, whereas each baseline is adapted to arbitrary periodic cells and tuned on the 300\,K validation split.

We tune the hyperparameters of each baseline in a separate search (Tables~\ref{tab:hparam_fno}--\ref{tab:hparam_window_mlp}), by successive halving~\citep{jamieson2016bestarm,karnin2013bandits} for FNO, LocalNO and the residual U-Net and manually for Window-MLP.
All four searches use the INDC loss, AdamW and cosine decay, and rank configurations by mean $\epsilon_\rho$, Eq.~\eqref{eq:rel_density_error}, over the 300\,K validation runs after 20 Anderson iterations from PC-SAFT DFT (Sec.~\ref{supp:solver}).
We train each selected configuration for 100 epochs, as we do for CAGE.

In the full test solves, LocalNO and Window-MLP stay near PC-SAFT DFT in density error.
FNO exceeds 50\,\% error and fails on about one solve in five.
The residual U-Net reaches 21.9\,\% mean error in the short validation solves, yet diverges at $10^9$\,Pa on two of three seeds in the full test solves, which raises its test error to $87.5 \pm 47.2$\,\%.

\begin{table}[!ht]
  \centering
  \caption{Hyperparameter search for FNO, covering 23 configurations.}
  \label{tab:hparam_fno}
  {\small%
  \begin{tabular}{lll}
  \toprule
  Hyperparameter & Search space & Selected \\
  \midrule
  Channel width & 32, 64, 128 & 64 \\
  Fourier layers & 4, 8, 16 & 4 \\
  Fourier modes per axis & 8, 16, 24 & 16 \\
  Spectral weight factorisation & dense, Tucker rank 0.1, Tucker rank 0.3 & Tucker rank 0.3 \\
  Feature normalisation & none, group, instance & none \\
  Peak learning rate & $10^{-4}$, $3\times10^{-4}$, $10^{-3}$, $3\times10^{-3}$ & $10^{-3}$ \\
  Weight decay & $10^{-5}$, $10^{-3}$, $10^{-2}$, $10^{-1}$ & $10^{-5}$ \\
  \bottomrule
  \end{tabular}}
\end{table}

\begin{table}[!ht]
  \centering
  \caption{Hyperparameter search for LocalNO, covering 42 configurations.}
  \label{tab:hparam_localno}
  {\small%
  \begin{tabular}{lll}
  \toprule
  Hyperparameter & Search space & Selected \\
  \midrule
  Channel width & 32, 64, 128 & 64 \\
  Operator layers & 4, 8, 16 & 4 \\
  Fourier modes per axis & 8, 16, 24 & 16 \\
  Spectral weight factorisation & dense, Tucker rank 0.1 & dense \\
  Local kernel cutoff radius & $0.258\sigma$, $0.5\sigma$, $1.0\sigma$, $1.5\sigma$, $2.0\sigma$ & $1.0\sigma$ (3.72\,\AA) \\
  Local kernel basis functions & 5, 9, 10, 17, 25, 33, 37 & 17 \\
  Local kernel angular order $l_{\max}$ & 1, 2 & 1 \\
  Feature normalisation & none, group & none \\
  Channel MLP & off, on & off \\
  Peak learning rate & $10^{-4}$, $3\times10^{-4}$, $10^{-3}$, $3\times10^{-3}$ & $10^{-3}$ \\
  Weight decay & $10^{-5}$, $10^{-3}$, $10^{-2}$, $10^{-1}$ & $10^{-2}$ \\
  \bottomrule
  \end{tabular}}
\end{table}

\begin{table}[!ht]
  \centering
  \caption{Hyperparameter search for the residual U-Net, covering 24 configurations, of which one, with three residual blocks per level, did not complete.
  Relative widths multiply the base width at level 0.}
  \label{tab:hparam_unet}
  {\small%
  \begin{tabular}{lll}
  \toprule
  Hyperparameter & Search space & Selected \\
  \midrule
  Base channel width at level 0 & 16, 32, 64 & 32 \\
  Relative channel widths by level & 1--2--8, 1--2--4--8, 1--2--4--16, 1--2--4--8--16 & 1--2--4--16 \\
  Residual blocks per level & 1, 2, 3 & 2 \\
  Group normalisation & on, off & on \\
  Peak learning rate & $10^{-5}$, $3\times10^{-5}$, $10^{-4}$, $3\times10^{-4}$, $10^{-3}$ & $3\times10^{-5}$ \\
  Weight decay & $10^{-5}$, $10^{-3}$, $10^{-2}$, $10^{-1}$ & $10^{-5}$ \\
  \bottomrule
  \end{tabular}}
\end{table}

\begin{table}[!ht]
  \centering
  \caption{Hyperparameter search for Window-MLP, covering 30 configurations.
  Weight decay is $10^{-5}$, and $3\times256$ denotes three layers of 256 units.}
  \label{tab:hparam_window_mlp}
  {\small%
  \begin{tabular}{lll}
  \toprule
  Hyperparameter & Search space & Selected \\
  \midrule
  Spherical window radius & 6.0, 12.0\,\AA & 6.0\,\AA \\
  Window node spacing & 0.3, 0.5\,\AA & 0.3\,\AA \\
  First-layer kernels & 128, 256, 512 & 128 \\
  Point-wise MLP hidden widths & 64--32, 128--64, 256--128, $3\times256$, $5\times256$, $3\times512$ & $3\times256$ \\
  Peak learning rate & $10^{-4}$, $3\times10^{-4}$, $10^{-3}$, $3\times10^{-3}$, $10^{-2}$, $3\times10^{-2}$ & $10^{-3}$ \\
  \bottomrule
  \end{tabular}}
\end{table}

\subsection{Kernel size}
\label{supp:kernel_size}

We test the cutoff radius $R$ and the shell normalisation on an earlier version of CAGE.
Relative to CAGE, it adds group normalisation and a block $L_1$ normalisation of the kernels, uses different lifting and output layers, and normalises each Gaussian shell by its analytic volume instead of $m_k$ (Sec.~\ref{supp:cage_spec}).
We call a difference between two variants statistically significant when the 95\,\% $t$ interval of their three seed-by-seed differences is above or below zero.

\begin{table}[!ht]
  \centering
  \caption{Performance of an earlier version of CAGE, omitting block $L_1$ normalisation, across cutoff radii $R$ with and without shell normalisation on all 1,065 test runs at 300\,K.
  Metrics follow Table~\ref{tab:architecture_comparison}, as mean $\pm$ standard deviation across three seeds.
  Solves start from PC-SAFT DFT rather than FMT, so CAGE reaches 4.72 rather than 4.77\,\%.
  \textsuperscript{a}\,One training seed reaches a density error of 15.2\,\%.}
  \label{tab:kernel_size}
  {\footnotesize\setlength{\tabcolsep}{3pt}%
  \begin{tabular}{lr*{6}{r@{\,}l}}
  \toprule
  & Params & \multicolumn{4}{c}{Density error / \%} & \multicolumn{4}{c}{Loading error / \%} & \multicolumn{4}{c}{Converged / \%} \\
  \cmidrule(lr){3-6}\cmidrule(lr){7-10}\cmidrule(lr){11-14}
  Radius & / M & \multicolumn{2}{c}{Normalised} & \multicolumn{2}{c}{Unnormalised} & \multicolumn{2}{c}{Normalised} & \multicolumn{2}{c}{Unnormalised} & \multicolumn{2}{c}{Normalised} & \multicolumn{2}{c}{Unnormalised} \\
  \midrule
  $0.5\sigma$ (1.86\,\AA) & 3.24 & 9.17 & {\scriptsize$\pm$\,5.25}\textsuperscript{a} & 8.35 & {\scriptsize$\pm$\,0.35} & 1.73 & {\scriptsize$\pm$\,2.38} & 0.455 & {\scriptsize$\pm$\,0.026} & 94.4 & {\scriptsize$\pm$\,2.3} & 99.4 & {\scriptsize$\pm$\,0.3} \\
  $1.5\sigma$ (5.58\,\AA) & 3.26 & 5.50 & {\scriptsize$\pm$\,0.37} & 6.76 & {\scriptsize$\pm$\,0.19} & 0.327 & {\scriptsize$\pm$\,0.023} & 0.381 & {\scriptsize$\pm$\,0.009} & 97.5 & {\scriptsize$\pm$\,1.6} & 99.3 & {\scriptsize$\pm$\,0.3} \\
  $3.23\sigma$ (12.0\,\AA) & 3.30 & 5.94 & {\scriptsize$\pm$\,0.27} & 7.57 & {\scriptsize$\pm$\,0.21} & 0.374 & {\scriptsize$\pm$\,0.054} & 0.411 & {\scriptsize$\pm$\,0.018} & 98.8 & {\scriptsize$\pm$\,0.4} & 99.7 & {\scriptsize$\pm$\,0.1} \\
  \addlinespace[3pt]
  CAGE, $1.5\sigma$ & 3.27 & 4.72 & {\scriptsize$\pm$\,0.42} & \multicolumn{2}{c}{--} & 0.336 & {\scriptsize$\pm$\,0.074} & \multicolumn{2}{c}{--} & 99.2 & {\scriptsize$\pm$\,0.6} & \multicolumn{2}{c}{--} \\
  \bottomrule
  \end{tabular}}
\end{table}

Across the three radii in Table~\ref{tab:kernel_size}, $R = 1.5\sigma$ gives the lowest mean error with and without shell normalisation, although the differences between radii are statistically significant only for unnormalised shells.
Omitting the shell normalisation raises the error significantly at both wider cutoffs.
At $0.5\sigma$, one of the three reference models is an outlier, and omitting the shell normalisation shifts the error with mixed signs across seeds.

\subsection{Dense and depthwise kernels}
\label{supp:dense_kernels}

Dense kernels, which mix channels inside the convolution, give no gain in accuracy over depthwise kernels and need more parameters.
A depthwise convolution, as in CAGE, gives each channel its own radial kernel (Sec.~\ref{supp:cage_spec}).
A dense convolution gives one to every pair of input and output channels, so each block has $C_\ell \times C_\ell$ kernels instead of $C_\ell$, built from the same $J_\ell$ Gaussians.
We test dense kernels in the earlier version of CAGE of Sec.~\ref{supp:kernel_size}, at the three cutoff radii of Table~\ref{tab:kernel_size} and with the same $4C_\ell$ MLP and protocol.
At $1.5\sigma$ and $3.23\sigma$, dense kernels raise the density error on all three seeds, although significantly only at $3.23\sigma$.
At these two cutoffs, they also increase the parameter count 2.5- and 4.1-fold (Table~\ref{tab:dense_kernels}).
At $0.5\sigma$, the difference has mixed signs across seeds, and dense kernels have the lower mean error only because one depthwise model is an outlier.

\begin{table}[!ht]
  \centering
  \caption{Depthwise and dense kernels in the earlier version of CAGE of Sec.~\ref{supp:kernel_size}, omitting block $L_1$ normalisation, across cutoff radii $R$ on all 1,065 test runs at 300\,K.
  Both variants keep the $4C_\ell$ MLP after the convolution, and solves start from PC-SAFT DFT as in Table~\ref{tab:kernel_size}.
  Metrics follow Table~\ref{tab:architecture_comparison}, as mean $\pm$ standard deviation across three seeds.
  \textsuperscript{a}\,One training seed reaches a density error of 15.2\,\%.}
  \label{tab:dense_kernels}
  {\footnotesize\setlength{\tabcolsep}{3pt}%
  \begin{tabular}{lrr*{6}{r@{\,}l}}
  \toprule
  & \multicolumn{2}{c}{Params / M} & \multicolumn{4}{c}{Density error / \%} & \multicolumn{4}{c}{Loading error / \%} & \multicolumn{4}{c}{Converged / \%} \\
  \cmidrule(lr){2-3}\cmidrule(lr){4-7}\cmidrule(lr){8-11}\cmidrule(lr){12-15}
  Radius & Depthwise & Dense & \multicolumn{2}{c}{Depthwise} & \multicolumn{2}{c}{Dense} & \multicolumn{2}{c}{Depthwise} & \multicolumn{2}{c}{Dense} & \multicolumn{2}{c}{Depthwise} & \multicolumn{2}{c}{Dense} \\
  \midrule
  $0.5\sigma$ (1.86\,\AA) & 3.24 & 5.25 & 9.17 & {\scriptsize$\pm$\,5.25}\textsuperscript{a} & 7.03 & {\scriptsize$\pm$\,0.79} & 1.73 & {\scriptsize$\pm$\,2.38} & 0.409 & {\scriptsize$\pm$\,0.045} & 94.4 & {\scriptsize$\pm$\,2.3} & 96.2 & {\scriptsize$\pm$\,1.0} \\
  $1.5\sigma$ (5.58\,\AA) & 3.26 & 8.19 & 5.50 & {\scriptsize$\pm$\,0.37} & 6.52 & {\scriptsize$\pm$\,0.63} & 0.327 & {\scriptsize$\pm$\,0.023} & 0.597 & {\scriptsize$\pm$\,0.360} & 97.5 & {\scriptsize$\pm$\,1.6} & 96.4 & {\scriptsize$\pm$\,2.2} \\
  $3.23\sigma$ (12.0\,\AA) & 3.30 & 13.6 & 5.94 & {\scriptsize$\pm$\,0.27} & 6.80 & {\scriptsize$\pm$\,0.45} & 0.374 & {\scriptsize$\pm$\,0.054} & 0.432 & {\scriptsize$\pm$\,0.029} & 98.8 & {\scriptsize$\pm$\,0.4} & 97.7 & {\scriptsize$\pm$\,2.9} \\
  \bottomrule
  \end{tabular}}
\end{table}

\subsection{Grid spacing}
\label{supp:grid_spacing}

Accurate results on the MOFs we test need a fine grid of 0.3\,\AA\ spacing.
The loading error rises for CAGE on every coarser grid, and for PC-SAFT DFT from 0.9\,\AA\ (Table~\ref{tab:grid_spacing}).
We retrain CAGE on the same GCMC runs with the voxel densities rebuilt at 0.6, 0.9 and 1.8\,\AA, and solve PC-SAFT DFT on the same grids.
CAGE loses its advantage over PC-SAFT DFT as the grid coarsens.
At 0.6\,\AA, its loading error is about three times that at 0.3\,\AA, although still half that of PC-SAFT DFT.
At 0.9\,\AA, the error is nine times that at 0.3\,\AA\ and equal to that of PC-SAFT DFT.
At 1.8\,\AA, CAGE has the higher loading error of the two, and only half of its solves converge.

This comparison tests the coarse grid as a whole and not the network alone.
Most of the error likely comes from the coarser grid.
We widen the Gaussian spacing $d_\ell$ of Eq.~\eqref{eq:basis} with the voxel spacing, and a growing share of the fluid has no training target.
The external potential is evaluated only at voxel centres, so a voxel that straddles a pore wall can have its centre inside the framework and receive no training target (Sec.~\ref{supp:targets}).
Such voxels hold 0.02\,\% of the GCMC loading at 0.3\,\AA, 5.2\,\% at 0.9\,\AA\ and 26\,\% at 1.8\,\AA.

\begin{table}[!ht]
  \centering
  \caption{CAGE retrained on coarser grids, and PC-SAFT DFT solved on the same grids, on all 1,065 test runs at 300\,K.
  The voxel densities of each grid are rebuilt from the same GCMC runs, and every solve starts from the FMT solution on that grid.
  CAGE is trained for 100 epochs with three seeds per grid, and the 0.3\,\AA\ row repeats Table~\ref{tab:architecture_comparison}.
  The cutoff is $R = 1.5\sigma$ throughout, and the number of Gaussians per level, $J_0$, $J_1$ and $J_2$, keeps the Gaussian spacing $d_\ell = R/(J_\ell - 1)$ near half the voxel spacing.
  Metrics follow Table~\ref{tab:architecture_comparison}.
  The GCMC loading of a run is the same on every grid, so loading errors compare directly across grids, whereas each density error is measured against the smoother GCMC density of its own grid.}
  \label{tab:grid_spacing}
  {\footnotesize\setlength{\tabcolsep}{2.5pt}%
  \resizebox{\textwidth}{!}{%
  \begin{tabular}{llrr*{4}{rr@{\,}l}}
  \toprule
  & & & & \multicolumn{3}{c}{Density error / \%} & \multicolumn{3}{c}{Loading error / \%} & \multicolumn{3}{c}{Converged / \%} & \multicolumn{3}{c}{Time / s} \\
  \cmidrule(lr){5-7}\cmidrule(lr){8-10}\cmidrule(lr){11-13}\cmidrule(lr){14-16}
  & Gaussians & Params & GCMC & PC-SAFT & & & PC-SAFT & & & PC-SAFT & & & PC-SAFT & & \\
  Voxel spacing & per level & / M & noise / \% & DFT & \multicolumn{2}{c}{CAGE} & DFT & \multicolumn{2}{c}{CAGE} & DFT & \multicolumn{2}{c}{CAGE} & DFT & \multicolumn{2}{c}{CAGE} \\
  \midrule
  0.3\,\AA\ ($0.081\sigma$) & 34, 18, 9 & 3.27 & 1.82 & 17.7 & 4.77 & {\scriptsize$\pm$\,0.46} & 2.20 & 0.323 & {\scriptsize$\pm$\,0.055} & 97.0 & 99.1 & {\scriptsize$\pm$\,0.6} & 1.99 & 3.16 & {\scriptsize$\pm$\,0.71} \\
  0.6\,\AA\ ($0.16\sigma$) & 18, 9, 5 & 3.25 & 0.979 & 32.9 & 9.84 & {\scriptsize$\pm$\,2.00} & 1.94 & 0.953 & {\scriptsize$\pm$\,0.456} & 98.8 & 89.8 & {\scriptsize$\pm$\,7.9} & 0.413 & 1.13 & {\scriptsize$\pm$\,0.23} \\
  0.9\,\AA\ ($0.24\sigma$) & 12, 7, 4 & 3.25 & 0.739 & 51.1 & 23.0 & {\scriptsize$\pm$\,1.2} & 2.81 & 2.88 & {\scriptsize$\pm$\,0.34} & 98.2 & 92.1 & {\scriptsize$\pm$\,4.7} & 0.500 & 0.876 & {\scriptsize$\pm$\,0.270} \\
  1.8\,\AA\ ($0.48\sigma$) & 7, 4, 2 & 3.24 & 0.445 & 83.6 & 81.2 & {\scriptsize$\pm$\,0.6} & 9.27 & 13.0 & {\scriptsize$\pm$\,0.6} & 99.9 & 49.6 & {\scriptsize$\pm$\,0.7} & 0.193 & 3.96 & {\scriptsize$\pm$\,0.95} \\
  \bottomrule
  \end{tabular}}}
\end{table}

\clearpage

\section{Training and loss}
\label{supp:training_loss}

\subsection{Training targets}
\label{supp:targets}

For the independent-noise direct-correlation (INDC) loss, Eq.~\eqref{eq:loss_direct}, each training pair takes its input density from one half of a GCMC run and computes its target direct correlation function $c_1$ from the other, decorrelated half. We invert the Euler--Lagrange relation, Eq.~\eqref{eq:el_density}, as
\begin{equation}
  c_1(\mathbf r) = \ln\bigl(\Lambda^3\rho(\mathbf r)\bigr) - \beta\mu + \beta V_{\mathrm{ext}}(\mathbf r)
  = \ln\frac{\rho(\mathbf r)}{\beta f} + \beta V_{\mathrm{ext}}(\mathbf r),
  \label{eq:c1_target}
\end{equation}
where $\rho(\mathbf r)$ is the density of the target half and $V_{\mathrm{ext}}(\mathbf r)$ is the framework--adsorbate potential. Substituting $\beta\mu = \ln(\Lambda^3\beta f)$ cancels $\Lambda$, so the target depends only on the sampled density, fugacity, temperature and framework potential. Voxels with $\rho\sigma^3 \le 10^{-3}$ carry too few sampled counts for a reliable logarithm and receive no target.

We form the two decorrelated halves either by splitting a trajectory in time or by partitioning crystal symmetries, depending on what each run stores. Where a run saves particle positions, we split its recorded configurations into contiguous first and second halves, to avoid the short-time correlation between consecutive Monte Carlo samples, and average each half over all crystal symmetry operations. Where a run stores only the voxel histogram, we partition the crystal symmetry operations into two non-overlapping sets and average the histogram over each set. Runs whose voxel grid has only the identity symmetry operation, such as $P1$ cells, cannot be split this way and are not part of the dataset.

We supplement training with analytic dilute samples to constrain the dilute limit, where GCMC histograms are sparse and the INDC loss gives dilute voxels little or no weight. Each sample pairs an ideal-gas density profile $\rho(\mathbf r) = \beta f\, e^{-\beta V_{\mathrm{ext}}(\mathbf r)}$ in a training framework with the direct correlation function in the dilute limit~\citep{hansen2013liquids}, $c_1(\mathbf r) = \int\mathrm d\mathbf r'\,f_M(\lvert\mathbf r - \mathbf r'\rvert)\,\rho(\mathbf r')$. Here $f_M(r) = e^{-\beta u(r)} - 1$ is the Mayer function of the methane pair potential $u$. We include these samples alongside simulated runs during multi-temperature training and fine-tuning (Sec.~\ref{supp:training}).

\subsection{Training}
\label{supp:training}

The density-profile benchmark (Fig.~\ref{fig:density_error}) and isotherm benchmark (Fig.~\ref{fig:isotherm_error}) evaluate one CAGE model, which we train in two stages (Table~\ref{tab:training_recipe}). In the first stage, we train with the INDC loss, Eq.~\eqref{eq:loss_direct}, on the 26,222 GCMC simulations of the training split (Sec.~\ref{supp:reference_sims}) and on analytic dilute samples (Sec.~\ref{supp:targets}). In the second stage, we fine-tune the model on cold, dense states. Both stages use AdamW~\citep{loshchilov2019adamw} with cosine learning-rate decay~\citep{loshchilov2017sgdr}.

\begin{table}
  \centering
  \caption{Training recipes of the CAGE model of Figs.~\ref{fig:density_error} and~\ref{fig:isotherm_error} and of the 300\,K benchmark (Sec.~\ref{supp:training}). All three use AdamW with weight decay $10^{-5}$, gradient-norm clipping to 1 and cosine learning-rate decay to zero. Cold, dense simulations lie at 110 to 130\,K and fugacities of at least $10^5$\,Pa, and anchor simulations are warmer or more dilute, which keeps the model accurate outside this range. Of the 4,000 anchor simulations, 1,800 are at 300\,K. Anchor simulations include the stability penalty of Eq.~\eqref{eq:loss_stab} on every third step.}
  \label{tab:training_recipe}
  \footnotesize\setlength{\tabcolsep}{3pt}
  \begin{tabular}{lccc}
    \toprule
    Setting & Training & Fine-tuning & 300\,K benchmark \\
    \midrule
    Frameworks & CoRE MOF 2014 and 2024 & CoRE MOF 2014 and 2024 & CoRE MOF 2024 \\
    Temperature / K & 110 to 500 & 110 to 500 & 300 \\
    GCMC simulations & 26,222 & \begin{tabular}[c]{@{}c@{}}1,217 cold, dense\\and 4,000 anchor\end{tabular} & 7,913 \\
    Length & 450 epochs & 12,000 steps & 100 epochs \\
    Samples per step & 3 & 1 & 1 \\
    Peak learning rate & $3\times10^{-4}$ & $1\times10^{-4}$ & $3\times10^{-4}$ \\
    Steps on cold, dense simulations & -- & 35\,\% & -- \\
    Steps on anchor simulations & -- & 56\,\% & -- \\
    Analytic dilute samples & 5\,\% & 9\,\% & -- \\
    \bottomrule
  \end{tabular}
\end{table}

For the 300\,K benchmark (Sec.~\ref{supp:protocol_300k}), we train each variant from random weights for 100 epochs with three random seeds on the 300\,K training split, unless a table states otherwise. Training uses the INDC loss and the AdamW settings of Table~\ref{tab:training_recipe}.

\subsection{The independent-noise direct-correlation loss}
\label{supp:indc}

The INDC loss, Eq.~\eqref{eq:loss_direct}, is
\begin{equation*}
  \mathcal L_{\mathrm{INDC}} = \sum_{\mathbf r}\rho^*_A(\mathbf r)\,\bigl[c_1^\theta(\mathbf r;[\rho_A],T) - c_{1,B}(\mathbf r)\bigr]^2,
\end{equation*}
with $\rho_A$ and $\rho_B$ the two decorrelated halves of a GCMC run (Sec.~\ref{supp:targets}), swapped randomly across training steps, $c_{1,B}$ the target from $\rho_B$ via Eq.~\eqref{eq:c1_target} and $\rho^*_A = \rho_A\sigma^3$. It changes plain mean squared error (MSE) in two ways. First, it computes the target $c_1$ from an independent density estimate rather than the input histogram. When the input and the target come from the same histogram, they share identical statistical fluctuations at every voxel, so a network can reduce its training loss by mapping sampling noise in $\ln\rho$ directly into $c_1^\theta$, which makes the iterative solver diverge. With decorrelated halves, reproducing the noise of $\rho_A$ raises the squared error against $c_{1,B}$, which removes the reward for copying noise. Second, the INDC loss weights each voxel by its reduced input density $\rho^*_A$, which focuses training on dense adsorption peaks and downweights noisy dilute voxels.

To separate the effects of the two changes, we train CAGE with four objectives on the 300\,K benchmark (Sec.~\ref{supp:protocol_300k}): plain MSE, decorrelated halves without the density weight, the full INDC loss, and the density weight without decorrelated halves. The two objectives without decorrelated halves take the input and the target from the histogram of the full run. For each trained model, we report the density error and the share of converged solves, and we probe 200 random test runs at their GCMC density to measure how the network responds to noise (Table~\ref{tab:training_objectives}).

To quantify noise copying directly, we add independent zero-mean Gaussian white noise $\eta(\mathbf r)$ of standard deviation 0.05 to $\ln\rho(\mathbf r)$ on voxels carrying a training target and define the self-response as
\begin{equation*}
  s = \frac{\sum_{\mathbf r}\eta(\mathbf r)\,\bigl[c_1^\theta(\mathbf r;[\rho e^{\eta}],T) - c_1^\theta(\mathbf r;[\rho],T)\bigr]}{\sum_{\mathbf r}\eta(\mathbf r)^2},
\end{equation*}
where the sums run over all voxels $\mathbf r$ with $\rho(\mathbf r)\sigma^3 > 10^{-3}$ (Sec.~\ref{supp:targets}), and $\eta(\mathbf r) = 0$ elsewhere. For small perturbations, $s$ estimates the mean diagonal entry $\partial c_1^\theta(\mathbf r)/\partial\ln\rho(\mathbf r)$ of the response matrix $\mathbf J$. It equals 1 when the network copies the noise exactly and is negative for the physical response, in which a higher density increases repulsion and lowers $c_1$. On the same 200 runs, the unstable share counts those where $\mathbf J$ has an eigenvalue with a real part of at least 1, the value at which no damping step can stabilise fixed-point iteration (Sec.~\ref{supp:finetune_loss}). Such runs can still converge, because the solver uses Anderson mixing.

\begin{table}[!ht]
  \centering
  \caption{CAGE trained with four objectives on the 300\,K benchmark (Sec.~\ref{supp:protocol_300k}), as mean $\pm$ standard deviation across three seeds.
  The relative density error $\epsilon_\rho$, Eq.~\eqref{eq:rel_density_error}, includes unconverged runs.
  The self-response $s$ and the unstable share are measured on 200 random test runs.}
  \label{tab:training_objectives}
  {\footnotesize%
  \begin{tabular}{lr@{\,}lr@{\,}lr@{\,}lr@{\,}l}
  \toprule
  Objective & \multicolumn{2}{c}{$\epsilon_\rho$ / \%} & \multicolumn{2}{c}{Converged / \%} & \multicolumn{2}{c}{$s$} & \multicolumn{2}{c}{Unstable / \%} \\
  \midrule
  Plain MSE & 13.9 & {\scriptsize$\pm$\,1.6} & 0.0 & {\scriptsize$\pm$\,0.0} & 0.865 & {\scriptsize$\pm$\,0.007} & 100.0 & {\scriptsize$\pm$\,0.0} \\
  $+$ decorrelated halves & 5.86 & {\scriptsize$\pm$\,0.36} & 94.3 & {\scriptsize$\pm$\,4.8} & $-$0.023 & {\scriptsize$\pm$\,0.004} & 9.5 & {\scriptsize$\pm$\,3.0} \\
  $+$ density weight (INDC) & 4.77 & {\scriptsize$\pm$\,0.46} & 99.1 & {\scriptsize$\pm$\,0.6} & $-$0.101 & {\scriptsize$\pm$\,0.013} & 3.0 & {\scriptsize$\pm$\,2.5} \\
  \midrule
  Density weight only & 8.42 & {\scriptsize$\pm$\,0.76} & 1.8 & {\scriptsize$\pm$\,1.2} & 0.496 & {\scriptsize$\pm$\,0.013} & 99.8 & {\scriptsize$\pm$\,0.3} \\
  \bottomrule
  \end{tabular}}
\end{table}

Nearly all solves converge with decorrelated halves and nearly none without. Trained with plain MSE, CAGE copies most of the input noise: its self-response is 0.865, every probed run is unstable and no solve converges. With decorrelated halves alone, the self-response drops to $-$0.023 and 94.3\,\% of the solves converge. The density weight alone does not remove the noise copying. It lowers the self-response to 0.496, but nearly all probed runs stay unstable and 98.2\,\% of the solves do not converge.

Added to decorrelated halves, the density weight improves accuracy. The density error falls from 5.86 to 4.77\,\% and the self-response from $-$0.023 to $-$0.101, and both changes are statistically significant. Convergence and the unstable share also improve on average, but neither change is statistically significant.

\subsection{Fine-tuning loss for cold, dense pores near saturation}
\label{supp:finetune_loss}

We fine-tune on cold, dense simulations, at 110 to 130\,K and fugacities of at least $10^5$\,Pa, so that iterative solves stay stable near pore saturation without CAGE becoming more compressible (Sec.~\ref{supp:saturation}). On these simulations, the fine-tuning objective combines the INDC loss with two fixed-point penalties evaluated at the GCMC density,
\begin{equation}
  \mathcal L_{\mathrm{FT}} = \mathcal L_{\mathrm{INDC}} + \mathcal L_{\mathrm{stab}} + \biggl[\ln\frac{\partial\ln N}{\partial(\beta\mu)} - \ln\frac{\operatorname{var}N_{\mathrm{box}}}{\langle N_{\mathrm{box}}\rangle}\biggr]^2,
  \label{eq:loss_ft}
\end{equation}
where $N$ is the predicted unit-cell loading and $N_{\mathrm{box}}$ is the total particle count in the GCMC simulation box.

In fixed-point iteration of Eq.~\eqref{eq:el_density}, $\ln\rho(\mathbf r)$ is updated through the network's predicted direct correlation function $c_1^\theta(\mathbf r)$, with parameters $\theta$. A small perturbation $\mathbf v = \delta\ln\rho$ therefore shifts $c_1^\theta$ by $\mathbf J\mathbf v$, where $\mathbf J = \partial c_1^\theta/\partial\ln\rho$ is the response matrix. Once positive amplification along a mode reaches $+1$, the shift in $c_1^\theta$ matches or exceeds the perturbation in $\ln\rho$, so no damping step can stabilise the iteration. The stability penalty therefore acts on the modes $\mathbf v_k$ that $c_1^\theta$ amplifies most at the GCMC density,
\begin{equation}
  \mathcal L_{\mathrm{stab}} = \sum_{k=1}^{K}\biggl[\max\biggl(0,\ \frac{\mathbf v_k\cdot\mathbf J\mathbf v_k}{\mathbf v_k\cdot\mathbf v_k} - 0.8\biggr)\biggr]^2,
  \label{eq:loss_stab}
\end{equation}
where $\mathbf v_k\cdot\mathbf J\mathbf v_k/(\mathbf v_k\cdot\mathbf v_k)$ is the amplification factor of mode $\mathbf v_k$ along itself, and the threshold of 0.8 keeps it below the $+1$ instability boundary. The modes are the $K \le 2$ leading eigenvectors of $\mathbf J$ whose eigenvalues have a real part above 0.8. We estimate them by Arnoldi iteration~\citep{arnoldi1951eigenvalue} and hold them fixed when differentiating $\mathcal L_{\mathrm{stab}}$.

The compressibility penalty matches the compressibility $\partial\ln N/\partial(\beta\mu)$, which is identical per unit cell or per simulation box, to the ratio $\operatorname{var}N_{\mathrm{box}}/\langle N_{\mathrm{box}}\rangle$ of the loading fluctuations in the same simulation~\citep{hansen2013liquids}. We evaluate $\partial\ln N/\partial(\beta\mu)$ by linear response around the GCMC density, where differentiating the Euler--Lagrange fixed point gives the response of $N$ to an infinitesimal shift in $\beta\mu$ (Sec.~\ref{supp:solver}).

Each fine-tuning step draws one sample from one of three groups (Table~\ref{tab:training_recipe}). About a third of the steps use cold, dense simulations, at 110 to 130\,K and fugacities of at least $10^5$\,Pa, which carry both penalties of Eq.~\eqref{eq:loss_ft}. These simulations cover only a small part of the temperature and fugacity range of the first training stage. Most other steps therefore use anchor simulations, which are GCMC simulations from the rest of that range, at a higher temperature or a lower fugacity. We add them to keep the model accurate over the whole temperature and fugacity range while it is fine-tuned on cold, dense states. Anchor simulations carry the stability penalty but not the compressibility penalty. The remaining steps are analytic dilute samples, which use $\mathcal L_{\mathrm{INDC}}$ alone. We clip the gradient of each loss term separately to norm at most 1, so that no single term dominates an update.

\clearpage

\section{Cold, dense pores near saturation}
\label{supp:saturation}

Cold, nearly full pores are the main limitation of CAGE.
Fine-tuning raises the convergence of DFT solves in this regime to above 90\,\%, but CAGE stays about seven times too compressible near saturation (Sec.~\ref{supp:cold_dense}) and overfills the narrowest pores (Sec.~\ref{sec:si_pore_size_error}).

The regime is hard to learn because, in a nearly full pore, a large change in $c_1$ comes with a very small change in density.
We characterise it by the compressibility $\kappa = (\partial\ln N/\partial\ln f)_T$, the slope of the isotherm on logarithmic axes, which equals 1 for an ideal gas, can exceed 1 during pore filling and falls towards zero on the plateau of a full pore.
In GCMC, loading fluctuations give $\kappa_{\mathrm{GCMC}} = \operatorname{var}N_{\mathrm{box}}/\langle N_{\mathrm{box}}\rangle$~\citep{hansen2013liquids}.
From Eq.~\eqref{eq:mu_ex}, the effective direct correlation function $\bar c_1 = \ln\langle e^{c_1(\mathbf r)}\rangle_{\mathrm{id}}$ and its isothermal slope are
\begin{equation}
  \bar c_1 = \ln\frac{N}{K_H f} = -\beta\bar\mu_{\mathrm{ex}},
  \qquad
  \left(\frac{\partial\bar c_1}{\partial\ln N}\right)_{\!T} = 1 - \frac{1}{\kappa},
  \label{eq:c1_pore}
\end{equation}
where $K_H$ is the unit-cell Henry constant and $f$ is the fugacity.
For $\kappa \ll 1$, $\bar c_1$ therefore falls about $1/\kappa$ times faster than $\ln N$ rises.
In GCMC, the loading rises only from 0.90 to $0.97\,N_{\max}$ while $\bar c_1$ drops by 11, as shown by the black curve in Fig.~\ref{fig:c1_loading}.
Two states with very different $c_1$ then have nearly the same density, with a difference that approaches GCMC noise, so fitting $c_1$ on equilibrium densities with the INDC loss barely constrains how steeply $c_1$ falls.

\subsection{Convergence and compressibility before and after fine-tuning}
\label{supp:cold_dense}

We compare CAGE before and after fine-tuning on 1,564 held-out GCMC runs with recorded $\kappa_{\mathrm{GCMC}}$, and we call the 170 runs below $\kappa_{\mathrm{GCMC}} = 0.01$ saturated.
The INDC-trained model is an earlier model, trained on the simulations in CoRE MOF 2014 frameworks only, and the fine-tuned model continues from it with the two penalties of Eq.~\eqref{eq:loss_ft}.
For each run, we record whether a DFT solve started from the FMT density converges (Sec.~\ref{supp:solver}), and we compute the compressibility $\kappa_\theta$ of CAGE at the GCMC density by linear response, Eq.~\eqref{eq:solver_response}.

Fine-tuning roughly doubles the share of converged solves near saturation (Table~\ref{tab:saturation_regimes}).
Before fine-tuning, this share falls from 98.2\,\% for $\kappa_{\mathrm{GCMC}} \ge 0.1$ to 45.9\,\% in the saturated runs, close to the 50.6\,\% of PC-SAFT DFT.
After fine-tuning, $92.9 \pm 1.6$\,\% of the saturated solves converge, as mean $\pm$ standard deviation across three fine-tuning seeds.
On isotherms at 119\,K in 24 held-out TMMC frameworks, fine-tuning likewise raises the share of converged states from 71.2 to 97.6\,\%.

Fine-tuning does not correct the compressibility of the saturated runs, however.
Down to $\kappa_{\mathrm{GCMC}} = 0.01$, the mean ratio $\kappa_\theta/\kappa_{\mathrm{GCMC}}$ stays between 0.97 and 1.02 for both models.
In the saturated runs, it is 6.98 before fine-tuning and $7.45 \pm 0.62$ after.
At the GCMC density of these states, the loading of CAGE thus responds about seven times more strongly to a change in fugacity than in GCMC.
With the stability penalty alone, the ratio roughly doubles on a separate set of saturated states (Sec.~\ref{supp:penalty_ablation}), so the compressibility penalty keeps it from rising.
Fine-tuning does reduce the runs with an unphysical $\kappa_\theta \le 0$, which the mean leaves out, from 37 to 5 of the 170 saturated runs for every seed.

\begin{table}[!ht]
  \centering
  \caption{Solver convergence and compressibility of CAGE before and after fine-tuning, on 1,564 held-out GCMC runs grouped by their compressibility $\kappa_{\mathrm{GCMC}}$.
  The ratio $\kappa_\theta/\kappa_{\mathrm{GCMC}}$ compares the compressibility of CAGE at the GCMC density with that of GCMC, as a geometric mean over the runs with $\kappa_\theta > 0$, and a ratio of 1 means agreement.
  For 31 runs, 13 of them saturated, GCMC gives only an upper bound on $\kappa_{\mathrm{GCMC}}$, which we use in its place, so the ratio of these runs is a lower bound.
  Fine-tuned values are mean $\pm$ standard deviation across three fine-tuning seeds.}
  \label{tab:saturation_regimes}
  {\footnotesize%
  \begin{tabular}{lrcr@{\,}lccr@{\,}l}
  \toprule
  & & \multicolumn{4}{c}{Converged / \%} & \multicolumn{3}{c}{$\kappa_\theta/\kappa_{\mathrm{GCMC}}$} \\
  \cmidrule(lr){3-6}\cmidrule(lr){7-9}
  $\kappa_{\mathrm{GCMC}}$ & Runs & INDC-trained & \multicolumn{2}{c}{Fine-tuned} & PC-SAFT DFT & INDC-trained & \multicolumn{2}{c}{Fine-tuned} \\
  \midrule
  $\ge 0.1$ & 1,075 & 98.2 & 99.8 & {\scriptsize$\pm$\,0.1} & 99.3 & 0.97 & 1.00 & {\scriptsize$\pm$\,0.00} \\
  0.01 to 0.1 & 319 & 70.5 & 95.4 & {\scriptsize$\pm$\,1.5} & 68.3 & 1.02 & 0.99 & {\scriptsize$\pm$\,0.02} \\
  $< 0.01$, saturated & 170 & 45.9 & 92.9 & {\scriptsize$\pm$\,1.6} & 50.6 & 6.98 & 7.45 & {\scriptsize$\pm$\,0.62} \\
  \bottomrule
  \end{tabular}}
\end{table}

\begin{figure}[!ht]
  \centering
  \includegraphics{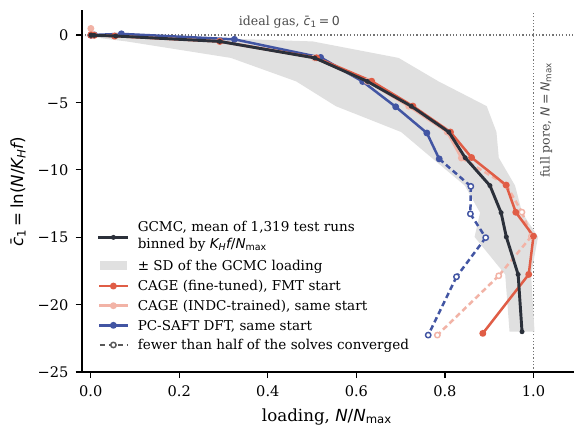}
  \caption{Effective direct correlation function $\bar c_1 = \ln[N/(K_H f)]$, Eq.~\eqref{eq:c1_pore}, against loading for GCMC (black), fine-tuned CAGE (red), INDC-trained CAGE (light red) and PC-SAFT DFT (blue).
  The loading is given relative to $N_{\max}$, here each framework's TMMC loading at 119\,K and $10^9$\,Pa.
  Each point averages the runs in one bin of $\ln(K_H f/N_{\max})$, over 1,319 held-out runs in the 103 TMMC frameworks, and the shading marks one standard deviation of the GCMC loading.
  Fine-tuned CAGE is the first of three fine-tuning seeds. DFT curves include all solves started from the FMT density, with the lowest-residual iterate where a solve fails. Open markers and dashed lines mark bins where fewer than half of the solves converge.
  At the lowest loadings, the INDC-trained model gives $\bar c_1 = 0.50$ instead of the ideal-gas value of zero, which the analytic dilute samples used in fine-tuning correct (Sec.~\ref{supp:targets}).}
  \label{fig:c1_loading}
\end{figure}

Plotting $\bar c_1$ against loading shows where CAGE overfills (Fig.~\ref{fig:c1_loading}).
Fine-tuned CAGE follows the GCMC curve up to about $0.85\,N_{\max}$ and lies to its right between $\bar c_1 = -11$ and $-15$, at loadings 3 to 6\,\% of $N_{\max}$ higher.
The INDC-trained model overfills to the same extent there.
The bend to lower loading at the highest fugacities is an artefact of failed solves, whose lowest-residual iterates are underfilled on average.

\subsection{Penalty ablation}
\label{supp:penalty_ablation}

We keep the compressibility penalty in Eq.~\eqref{eq:loss_ft} because the stability penalty on its own makes CAGE more compressible near saturation (Table~\ref{tab:penalty_ablation}).
To separate the two penalties, we fine-tune CAGE once with both and once with the stability penalty alone, with three seeds each, and evaluate both versions on 26 cold, dense states between 110 and 128\,K that we used as diagnostics while developing the fine-tuning.
These states and the model before fine-tuning differ from those of Table~\ref{tab:saturation_regimes}, so the ratios of the two tables cannot be compared directly.

Either version raises the number of converged solves from 8 to about 20 of 26.
With the stability penalty alone, however, $\kappa_\theta/\kappa_{\mathrm{GCMC}}$ on the 15 saturated states roughly doubles, from 12.0 to between 21.8 and 28.1, and we have not identified the cause of this rise.
With both penalties, the ratio stays between 6.3 and 12.8.
The compressibility penalty thus offsets the rise caused by the stability penalty, which is consistent with the nearly unchanged ratio in Table~\ref{tab:saturation_regimes}.

\begin{table}[!ht]
  \centering
  \caption{Fine-tuning with the stability penalty alone and with both penalties of Eq.~\eqref{eq:loss_ft}, for three seeds each, compared with the model before fine-tuning on 26 cold, dense diagnostic states.
  Converged solves are counted out of 26 and start from the GCMC density.
  The geometric-mean $\kappa_\theta/\kappa_{\mathrm{GCMC}}$ covers states with $\kappa_\theta > 0$, separately for the 15 states below $\kappa_{\mathrm{GCMC}} = 0.01$ and the 11 states at or above it.
  The model before fine-tuning is the result of the first training stage of Sec.~\ref{supp:training}. Both fine-tuned versions follow that section, except that their 4,000 anchor runs include 1,200 instead of 1,800 runs at 300\,K.}
  \label{tab:penalty_ablation}
  {\footnotesize%
  \begin{tabular}{lccc}
  \toprule
  & & \multicolumn{2}{c}{$\kappa_\theta/\kappa_{\mathrm{GCMC}}$} \\
  \cmidrule(lr){3-4}
  & Converged & $\kappa_{\mathrm{GCMC}} < 0.01$ & $\kappa_{\mathrm{GCMC}} \ge 0.01$ \\
  \midrule
  Before fine-tuning & 8 & 12.0 & 0.92 \\
  Stability penalty only & 21 / 22 / 21 & 24.4 / 28.1 / 21.8 & 1.28 / 1.23 / 1.60 \\
  Both penalties & 21 / 19 / 20 & 12.8 / 6.3 / 8.2 & 0.82 / 1.15 / 0.99 \\
  \bottomrule
  \end{tabular}}
\end{table}

\subsection{Pore-size dependence of isotherm errors}
\label{sec:si_pore_size_error}

\begin{figure}[p]
  \centering
  \captionsetup{font=small}
  \includegraphics[width=0.95\textwidth]{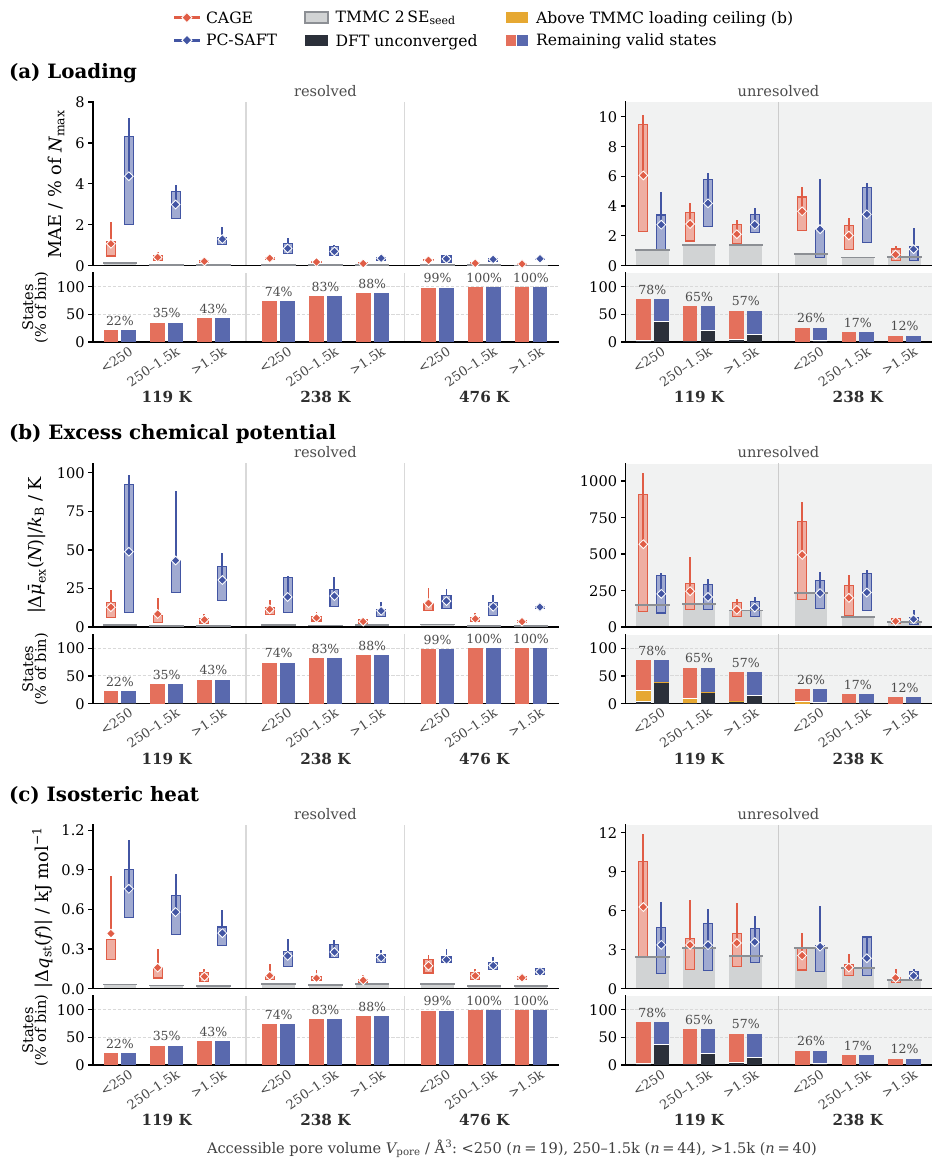}
  \caption{Isotherm errors of CAGE (red) and PC-SAFT DFT (blue) against TMMC across bins of pore volume below 250\,\AA$^3$ (19 frameworks), 250 to 1,500\,\AA$^3$ (44) and above 1,500\,\AA$^3$ (40), scored as in Fig.~\ref{fig:isotherm_error}.
  Rows show per-framework mean absolute errors on matched converged states in (a)~loading as a percentage of $N_{\max}$, (b)~excess chemical potential, Eq.~\eqref{eq:mu_ex}, and (c)~isosteric heat, Eq.~\eqref{eq:q_st}, omitting 15 unresolved states at 476\,K.
  Diamonds mark means, bars interquartile ranges, whiskers one standard deviation above the mean and grey bars mean TMMC uncertainty $2\,\mathrm{SE}_{\mathrm{seed}}$.
  Lower strips show state shares, with unconverged solves in black and above-ceiling states in yellow in (b).
  The isotherms are solved with the smaller iteration budgets of Sec.~\ref{supp:solver_settings}, and their values differ from those of Fig.~\ref{fig:isotherm_error} (Sec.~\ref{supp:cold_dense}). For instance, 11.6\,\% of the unresolved states at 119\,K lie above the TMMC loading ceiling here, against 9.4\,\% in Fig.~\ref{fig:isotherm_error}.}
  \label{fig:pore_size_dependent_error}
\end{figure}

Binning the 103 TMMC frameworks by the pore volume of the unit cell shows that CAGE outperforms PC-SAFT DFT in every bin on resolved states, whereas its largest errors lie in unresolved narrow pores, where it overfills (Fig.~\ref{fig:pore_size_dependent_error}).
We define $V_{\mathrm{pore}} = \phi V_{\mathrm{uc}}$, with $V_{\mathrm{uc}}$ the unit-cell volume and $\phi$ the porosity, the fraction of grid voxels with $V_{\mathrm{ext}}/k_B < 3{,}000$\,K.
Because $V_{\mathrm{pore}}$ is extensive, frameworks below 250\,\AA$^3$ confine methane to cavities one to two diameters wide, whereas the 250 to 1,500\,\AA$^3$ bin can mix wider pores with narrow pores in larger unit cells.

On resolved states, the errors of CAGE shrink in wider pores across all observables (Fig.~\ref{fig:pore_size_dependent_error}, resolved).
At 119\,K, its loading error falls from 1.06\,\% of $N_{\max}$ in the smallest bin to 0.20\,\% in the largest, against 4.37 and 1.29\,\% for PC-SAFT DFT.
On unresolved states, CAGE trails PC-SAFT DFT in loading only below 250\,\AA$^3$ (Fig.~\ref{fig:pore_size_dependent_error}a, unresolved).
In this bin, TMMC leaves 78\,\% of the states at 119\,K unresolved, and PC-SAFT DFT fails to converge on 49\,\% of them, against 3.6\,\% for CAGE (black in the lower strips).
Where both functionals converge, CAGE overfills by 4.8\,\% of $N_{\max}$ on average and has a mean loading error of 6.1\,\%, against 2.7\,\% for PC-SAFT DFT and a TMMC uncertainty of 1.1\,\%.
The overfilling also pushes states above the TMMC loading ceiling, the highest loading covered by TMMC (Sec.~\ref{supp:tmmc}).
Among the unresolved states at 119\,K, the share of states above the ceiling falls from 27\,\% below 250\,\AA$^3$ to 12\,\% in the middle bin and 0.4\,\% above 1,500\,\AA$^3$ (yellow in the lower strip of Fig.~\ref{fig:pore_size_dependent_error}b).

\begin{figure}[!ht]
  \centering
  \includegraphics[width=\textwidth]{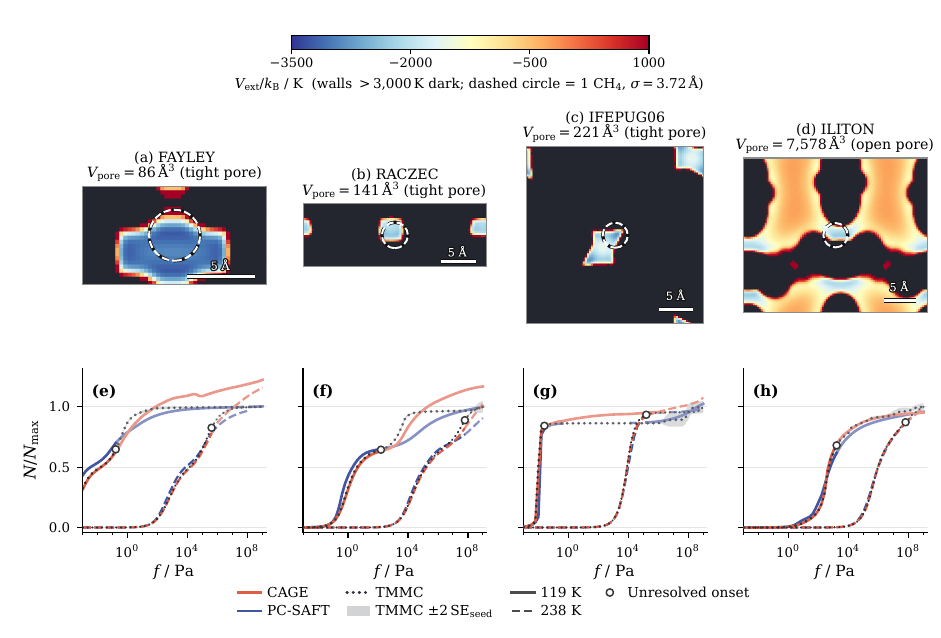}
  \caption{Three frameworks with narrow pores compared with an open framework.
  (a--d)~Cross-sections of $V_{\mathrm{ext}}(\mathbf r)/k_B$, with walls above 3,000\,K dark and a dashed circle marking one methane diameter ($\sigma = 3.72$\,\AA), for \texttt{FAYLEY} ($V_{\mathrm{pore}} = 86$\,\AA$^3$), \texttt{RACZEC} (141\,\AA$^3$), \texttt{IFEPUG06} (221\,\AA$^3$) and \texttt{ILITON} (7,578\,\AA$^3$).
  (e--h)~Converged loading isotherms relative to $N_{\max}$ at 119\,K (solid) and 238\,K (dashed) for CAGE (red), PC-SAFT DFT (blue) and TMMC (dotted) with $\pm 2\,\mathrm{SE}_{\mathrm{seed}}$ shading.
  Open circles mark the first unresolved state (Fig.~\ref{fig:isotherm_error}), beyond which curves fade, and unconverged DFT stretches are omitted.}
  \label{fig:tight_pore_examples}
\end{figure}

In \texttt{FAYLEY}, \texttt{RACZEC} and \texttt{IFEPUG06}, three frameworks with narrow pores, CAGE follows the TMMC isotherm up to the first unresolved state and exceeds the isotherm at high fugacity, whereas it matches TMMC throughout in the open framework \texttt{ILITON} (Fig.~\ref{fig:tight_pore_examples}).
In \texttt{FAYLEY} and \texttt{RACZEC}, CAGE first lags behind a step in the TMMC isotherm before it overfills.
Because TMMC insertions also stall earliest in narrow cavities and can introduce a systematic under-sampling bias (Sec.~\ref{supp:tmmc}), the discrepancy in narrow pores combines overfilling by CAGE with a possible bias in the reference.

\end{document}